\pdfoutput=1
\documentclass[10pt]{article}

\usepackage[a4paper, textwidth=5.5in, textheight=9in, centering]{geometry}
\usepackage[T1]{fontenc}
\usepackage{amsmath}
\usepackage{newtxtext, newtxmath}
\usepackage{bm}
\usepackage{microtype}
\usepackage{graphicx}
\usepackage{booktabs}
\usepackage{siunitx}  
\usepackage{enumitem}
\usepackage[font=small, labelfont=bf]{caption}
\usepackage{titlesec}
\usepackage[numbers, sort&compress]{natbib}
\usepackage{xcolor}
\PassOptionsToPackage{hyphens}{url}
\usepackage[colorlinks, allcolors=blue!50!black]{hyperref}
\usepackage[capitalise, noabbrev]{cleveref}

\setlist{itemsep=1pt, parsep=0pt, topsep=2pt}

\titleformat*{\section}{\large\bfseries}
\titleformat*{\subsection}{\normalsize\bfseries}
\titleformat*{\subsubsection}{\normalsize\bfseries}
\titlespacing*{\section}{0pt}{2ex plus 0.5ex}{1ex}
\titlespacing*{\subsection}{0pt}{1.5ex plus 0.5ex}{0.5ex}
\titlespacing*{\subsubsection}{0pt}{1.5ex plus 0.5ex}{0.5ex}
\titlespacing*{\paragraph}{0pt}{5.5pt plus 1pt minus 0.2pt}{1em}

\makeatletter
\renewcommand{\maketitle}{%
  \thispagestyle{empty}%
  {\centering
    {\LARGE\bfseries\@title\par}
    \vspace{0.4in}
    {\fontsize{11}{13.5}\selectfont\@author\par}
    \vspace{0.15in}
    {\small\affiliations\par}
    \vspace{0.5in}}}
\makeatother

\renewenvironment{abstract}
  {\begin{center}\large\bfseries Abstract\end{center}%
   \list{}{\setlength{\leftmargin}{0.5in}\setlength{\rightmargin}{0.5in}}%
   \item\relax}
  {\endlist}

\title{Affordable Symmetries for Ultrafast Jet Tagging}
\author{Patrick Odagiu\textsuperscript{1}, Amish Gogia\textsuperscript{1}, Karina-Sanziana Stelea\textsuperscript{1}, Matthias Bonvin\textsuperscript{1},\\
Maximilian Herde\textsuperscript{2}, Siddhartha Mishra\textsuperscript{2}, Thea K. Aarrestad\textsuperscript{1}}
\newcommand{\affiliations}{\textsuperscript{1}Institute for Particle Physics and Astrophysics, ETH Zurich, Switzerland\\
\textsuperscript{2}Computational and Applied Mathematics Laboratory, ETH Zurich, Switzerland}

\AtBeginDocument{\everymath\expandafter{\the\everymath\pdfinterwordspaceoff\aftergroup\pdfinterwordspaceon}\everydisplay\expandafter{\the\everydisplay\pdfinterwordspaceoff\aftergroup\pdfinterwordspaceon}}
\pdfinterwordspaceon
\begin{document}

\maketitle

\begin{abstract}
State-of-the-art jet taggers embed symmetry invariances into their architectures.
We measure the impact of problem-relevant symmetries for the jet tagging~task.
Thus, five jet tagger models are forced to learn symmetry invariances through data augmentation or a symmetry-consistency loss.
We~find that the choice of input features matters more than learning a symmetry and that the only productive symmetries to consider are rotations about the beam axis and Lorentz boosts along~it.
We design a model that has these symmetries embedded into its architecture, called lifted vector neurons.
This architecture is synthesised on a field-programmable gate array and satisfies trigger conditions: sub-100\,ns inference and minimal resources. 
The lifted vector neurons model is the first ultrafast symmetry-embedded jet tagger.
\end{abstract}

\clearpage

\section{Introduction}

Proton-proton collisions at the Large Hadron Collider (LHC) produce a diverse array of particles, among which are quarks, gluons, $W$ bosons, $Z$ bosons, and top quarks.
The top quarks and the bosons can decay to light quarks, which, like gluons, hadronise.
The resulting hadrons reach the detector as collimated sprays of particles, called jets.
Jet~tagging is the procedure through which a jet's origin particle is determined from its detector signature.
Accurate jet tagging is central to the LHC's physics~programme. 
In the past few years, deep neural networks have started to become more popular than the classic jet tagging paradigm that relies on building jet substructure observables~\cite{Larkoski:2017jix, Kasieczka:2019dbj}.
Physical symmetry invariances fix part of what a neural network tagger must learn: beam rotations, beam boosts and constituent reorderings barely change the jet detector signature.

There are three main ways in which a neural network tagger can be made to respect these symmetries. 
First, through its inputs, by constructing an input space that is already invariant under the desired symmetries~\cite{deOliveira:2015xxd, Li:2022xfc}.
Second, by actively learning from symmetry-transformed training jets or from a loss that penalises a change of the output under the considered symmetry transformation~\cite{Hebbar:2025adf, Dillon:2021gag, Liu:2023dio}.
Third,~by directly embedding the symmetry in the neural network's architecture, which then respects the symmetry exactly no matter how it is trained.
If there are no computational constraints, then the third way produces the most accurate jet taggers: LGN~\cite{Bogatskiy:2020tje}, LorentzNet~\cite{Gong:2022lye}, PELICAN~\cite{Bogatskiy:2022czk, Bogatskiy:2023nnw}, L-GATr~\cite{Spinner:2024hjm, Brehmer:2024yqw}, and LLoCa~\cite{Spinner:2025prg, Favaro:2025pgz} are built on the Lorentz group and dominate benchmarks~\cite{Kasieczka:2019zenodo, Qu:2022zenodo, Favaro:2025zenodo}.
However, the data do not exhibit invariance under the full Lorentz group: the continuous symmetries present in the data are rotations about the beam axis and Lorentz boosts along it.
Therefore, the leading versions of the symmetry-embedded taggers break the full Lorentz group down to SO(2) by adding beam reference vectors to their input.
Without these vectors, L-GATr and LLoCa are barely better than networks with no built-in symmetry~\cite{Brehmer:2024yqw, Favaro:2025pgz, Favaro:2026amj}.
The symmetry-embedded models are also computationally expensive and use pair operations that grow quadratically with the number of constituent particles that~a~jet~has~\cite{Bogatskiy:2023nnw}.
It~is therefore important to determine which symmetries are worth embedding into a network, and at what cost they come, especially for applications where computational resources are limited and extremely strict time constraints exist.

Computational constraints are incredibly relevant in the Level-1 trigger of the Compact Muon Solenoid (CMS) experiment at the High-Luminosity LHC, where a lot of jet tagging will happen. 
There,~CMS~will reduce a 40\,MHz collision rate to at most 750\,kHz within 12.5\,\textmu s using algorithms deployed on field-programmable gate arrays (FPGAs)~\cite{Zabi:2020gjd}.
The particle constituents of a jet arrive at the tagger as particle-flow candidates, specified by their transverse momentum and direction~\cite{Zabi:2020gjd}.
From these constituents, jets are clustered and tagged within the roughly 1\,\textmu s that the correlator layer allows~\cite{Summers:2023qbt, Schaefer:2025moh}.
Within this budget, the FPGA jet-tagging literature targets about 100\,ns per constituent-based inference~\cite{Duarte:2018ite, Odagiu:2024bkp, Que:2025mhf}.
The~Lorentz-equivariant architectures mentioned in the previous paragraph~\cite{Bogatskiy:2020tje, Gong:2022lye, Bogatskiy:2022czk, Bogatskiy:2023nnw, Spinner:2024hjm, Brehmer:2024yqw, Spinner:2025prg, Favaro:2025pgz} are far too costly at their published sizes, and their small versions were proposed for the trigger but never synthesised~\cite{Bogatskiy:2023fug, Petitjean:2025zjf}.
The neural network taggers that have been shown to meet Level-1 constraints~\cite{Duarte:2018ite, Moreno:2019bmu, Que:2022kmo, Odagiu:2024bkp, Sun:2025ssy, Que:2025mhf, Coppi:2026tjm, Laatu:2025xsw, Zheng:2026juf, Cox:2026csz} embed at most permutation invariance in their architectures.
None of these has measured what a continuous symmetry is worth or built one into its architecture.

Actively learning a symmetry does not affect the inference cost of a model and would suit the~trigger. 
However, previous studies have not determined whether the models produced this way can be as performant as the symmetry-embedded ones~\cite{Bogatskiy:2022hub, Thais:2023hmb, Hebbar:2025adf, Petitjean:2025zjf, Favaro:2026amj}.
Therefore, in this work we first measure which symmetries are rewarded in the jet tagging task and whether learning them is as good as embedding them. 
To this end, we use five architectures from the FPGA jet-tagging literature and employ augmentation or a symmetry-consistency loss to make them learn invariance with respect to rotations about the beam, boosts along it and, as a control, three-dimensional rotations.
Second, we embed exactly the symmetries which are deemed useful, namely SO(2) and SO(1,1) boosts along the beam, in a new architecture: lifted vector neurons (LVN). 
The~LVN models combine vector neurons~\cite{deng2021vector} with learned-weight energy flow moments~\cite{Komiske:2019asc} and are exact under both symmetries of the beam axis, at a cost linear in the number of particle constituents pertaining to a jet.
We quantise and synthesise the LVN on an FPGA, showing that it respects the computational constraints imposed by the Level-1 trigger; the results are compared with the current state of the art in Ref.~\cite{Que:2025mhf}.

\clearpage

\section{Data and its symmetries}
\label{sec:data}

\begin{figure}[t]
  \centering
  \includegraphics[width=0.95\linewidth]{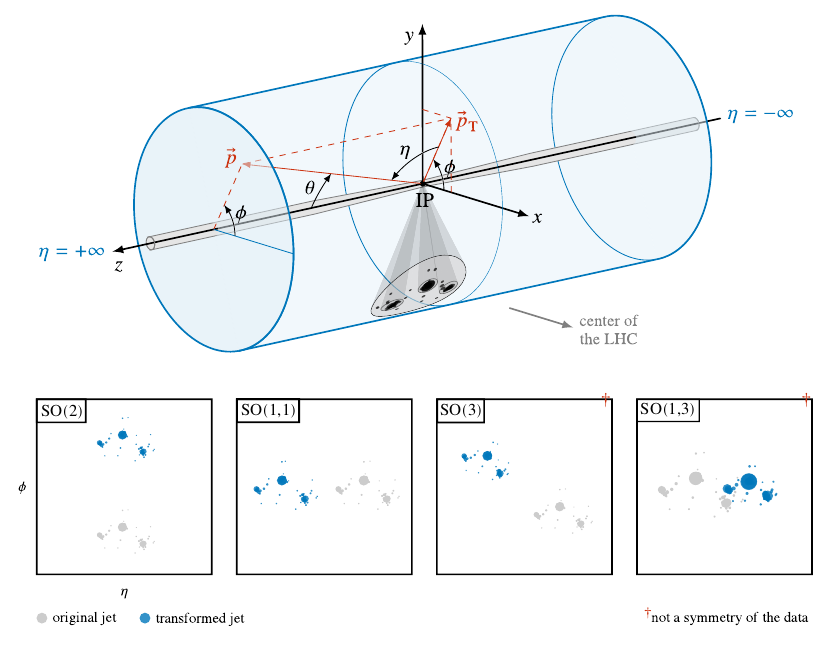}
  \caption{
  The coordinate system of the Compact Muon Solenoid (CMS) detector, together with a representation of a jet originating from a top quark.\protect\footnotemark{}
  The $z$ axis defines the beam line and IP is the CMS interaction point.
  The~remaining symbols are the standard collider coordinates, as described in Ref.~\cite{Moreno:2019bmu}.
  The bottom row shows how the constituents of the top quark jet transform under the shown groups.
  For $\mathrm{SO}(2)$ the jet is rotated 1\,rad about $z$, $\mathrm{SO}(1, 1)$ involves a rapidity-0.8 boost along $z$, $\mathrm{SO}(3)$ is a 1\,rad rotation about $(1, 1, 1)$, and $\mathrm{SO}(1,3)$ is a rapidity-0.8 boost along the reversed jet axis, tilted $30^\circ$ towards $-z$; the area of each constituent is $\propto p_\mathrm{T}$.
  }
  \label{fig:data}
\end{figure}
\footnotetext{The cylinder is adapted from the CMS coordinate-system figure by Izaak Neutelings, \url{https://tikz.net/axis3d_cms/}.}

The \texttt{hls4ml} LHC jet dataset (150 particles)~\cite{Pierini:2020zenodo, Duarte:2018ite, Moreno:2019bmu} is used for two main reasons: it seeded the development of several FPGA taggers~\cite{Odagiu:2024bkp, Que:2025mhf, Laatu:2025xsw, Zheng:2026juf} and it contains all the necessary features to facilitate the study of symmetries presented in this work.
Each sample in this dataset represents a jet, which is comprised of up to 150 constituent particles. 
The jets are constructed using the anti-$k_\mathrm{T}$ algorithm \cite{Cacciari:2008gp} with a jet radius of $R = 0.8$ and transverse momentum $p_\mathrm{T}$ near 1\,TeV; they originate from gluons, light quarks, $W$ bosons, $Z$ bosons, and top quarks, simulated from proton-proton collisions at 13\,TeV~\cite{Coleman:2017fiq}.
The constituents in each jet are sorted by decreasing $p_\mathrm{T}$. 
We study three instances of this dataset by using the $N=16,50,150$ highest-$p_\mathrm{T}$ constituents. 
The $N=16$ case represents the baseline at which trigger jet taggers operate, $N=50$ is close to the median number of constituents in the dataset, and $N=150$ includes everything.
Moreover, we consider three different representations for each constituent instance: Cartesian $[p_x, p_y, p_z, E]$, cylindrical $[p_\mathrm{T}, \eta, \phi]$, or cylindrical-relative $[p_\mathrm{T}, \eta_\mathrm{rel}, \phi_\mathrm{rel}]$; see Fig.~\ref{fig:data} for a visual guide.
The relative coordinates are measured from the axis given by the $N$ kept constituents.
The dataset is split into three subsets of jets: 496\,000 for training, 124\,000 for validation, and 260\,000 for testing, which is called the \emph{main} split of the data.
We also employ a $k$-fold splitting of the dataset.
In this latter splitting, the training and validation subsets are merged and split into $k=5$ equal subsets; the test split is unchanged. 
This is done to enable uncertainty estimation, through the standard $k$-folding procedure.

Fig.~\ref{fig:data} shows how different symmetry groups act on a sample top quark jet from the studied dataset. 
Two groups are symmetries of the underlying physics: rotations about the beam, SO(2), and boosts along it, SO(1,1).
The rotations are an exact symmetry; the boosts are an approximate one, since a boost moves each jet to a different rapidity.
Conversely, the other two groups shown in Fig.~\ref{fig:data} are not symmetries of the data. 
The~SO(3) rotations of the momentum vectors are used as a control. 
Meanwhile, boosts in random directions serve only as a check of the Lorentz-exact networks and are probed but not tabulated.
Every transform in this work, whether for augmentation, the loss or the probe, is drawn as follows. 
One transform is drawn per jet and batch, and once per test jet in the probe: rotations uniformly on the group and boost rapidities uniformly on $[-1, 1]$ with no restriction to the detector~\cite{Dillon:2021gag}. 
The $[p_\mathrm{T}, \eta_\mathrm{rel}, \phi_\mathrm{rel}]$ representation is manifestly invariant to rotations about the beam axis and, up to the masses of the jet and its constituents, to boosts along it.
The SO(2), SO(1,1), and SO(3) groups are used in conjunction with the described dataset to study the effect of symmetries on jet tagging, with a particular focus on trigger applications.
In~App.~\ref{app:top}, we repeat the measurements on a different dataset exhibiting the same symmetries to show our findings transfer.

\section{Adding a symmetry}
\label{sec:routes}

\begin{figure}[t]
  \centering
  \includegraphics[width=\linewidth]{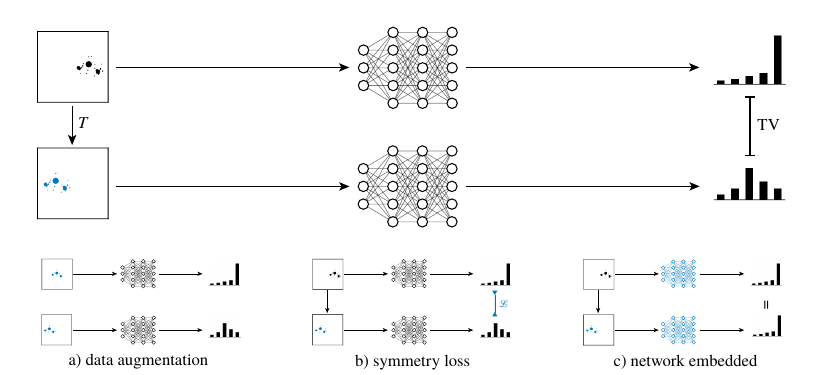}
  \caption{
The top subfigure depicts a jet $x$ (black) and its transform $Tx$ (blue) as they pass through one network $f$ to produce different outputs.
The paired total variation (TV) is computed between the two softmax outputs, as defined in Eq.~\ref{eq:tv}.
The bottom subfigures show three ways to add a symmetry to a machine learning algorithm: 
(a) data augmentation, where the network trains on transformed jets; 
(b) symmetry-consistency loss, where $\mathcal{L}$ pulls $f(x)$ and $f(Tx)$ together; 
(c) network embedded, where $f(x)=f(Tx)$ is a feature of the network. 
}
  \label{fig:routes}
\end{figure}

A jet tagger $f$, represented by a machine learning algorithm, is invariant under a symmetry group when $f(Tx) = f(x)$ for every jet $x$ and every element $T$ of the group. 
We explore three ways in which a network can learn this property, depicted in Fig.~\ref{fig:routes}: data augmentation in Fig.~\ref{fig:routes}(a), a penalty in the loss function $\mathcal{L}$ of the training algorithm in Fig.~\ref{fig:routes}(b), or embedding the symmetry into the architecture of the neural network in Fig.~\ref{fig:routes}(c). 
A baseline is defined as the version of the neural network that does not exhibit any symmetry-learning~paradigm.
After a network is trained under any of these routes, or as a baseline, we measure how well it learned the~symmetry.
The~procedure is depicted at the top of Fig.~\ref{fig:routes}: an input $x$ from the test subset and the symmetry-transformed input $Tx$ are passed through the trained network, with one $T$ drawn per jet, after which we compute the paired total variation
\begin{equation}
  \mathrm{TV} = \Bigl\langle \frac{1}{2} \sum_k \lvert p_k - q_k \rvert \Bigr\rangle,
  \label{eq:tv}
\end{equation}
where $p$ and $q$ are the softmax outputs and $k$ runs over the jet classes, i.e., $k\in\{1,2,3,4,5\}$ for the dataset described in Sec.~\ref{sec:data}.
The quantities $p$ and $q$ are probability vectors, and thus $\mathrm{TV} \in [0, 1]$.
TV~is zero for an invariant network and one when the two outputs have disjoint support.

\paragraph{Augmentation.} 
Every sample $x$ in the training dataset is replaced by $Tx$, with the label unchanged. 
The $Tx$ counterpart is computed every time $x$ enters a batch, such that $f$ never sees an untransformed~jet. 
The transformations follow the distributions of the features described in Sec.~\ref{sec:data} and we do not tune their strength.
Then, $T$ is applied to the momentum four-vector $(E, p_x, p_y, p_z)$ of each constituent, from which $p_\mathrm{T}$, $\eta$, $\phi$ and the relative angles are recomputed. 
The axis of the jet is computed from the transformed constituents, after truncating them to $N=16,50,150$. 
The padded constituents remain the same under $T$ and thus every jet's original multiplicity is preserved.
Every feature set is thus recomputed from the same transformed four-momenta. 
The constituents are not reordered after a transformation.
The SO(2) rotations about the beam axis and the SO(1,1) boosts along it leave every $p_\mathrm{T}$ unchanged and hence the ordering of the untransformed jet is preserved exactly.
In~contrast,~an~SO(3) rotation mixes $p_\mathrm{T}$ with $p_z$; the MLP and the Linformer, which give each slot weights of its own, then read the constituents in the untransformed jet's order, which is no longer descending in $p_\mathrm{T}$.
DeepSets, JEDI-linear, and JetFormer, which treat a jet as a set, are unaffected by the order of the slots.
Furthermore, because SO(3) is not a symmetry of the data, its $Tx$ produces training jets in directions where there is no original jet.
The network then learns on jets it is never scored on, which is how accuracy is lost by imposing a group that the data do not exhibit.

\paragraph{Symmetry-consistency loss (SCL).} 
The SCL approach consists of adding $\mathcal{L}_\mathrm{SCL}$ to the loss function:
\begin{equation}
  \mathcal{L} = \mathcal{L}_\mathrm{CE} + w \, \mathcal{L}_\mathrm{SCL}, \qquad \mathcal{L}_\mathrm{SCL} = \bigl\langle \lVert f(x) - f(Tx) \rVert_2 \bigr\rangle,
  \label{eq:scl}
\end{equation}
where $\mathcal{L}_\mathrm{CE}$ is the conventional cross-entropy loss, $w$ is a tunable weight, and the mean in the $\mathcal{L}_\mathrm{SCL}$ definition runs over the jets of a batch.
Note that $f$ here represents the logits of a network, not its softmax output. 
The form of $\mathcal{L}_\mathrm{SCL}$ in Eq.~\ref{eq:scl} is a form of SEAL, introduced in \citet{Hebbar:2025adf}, but here the norm is not squared.
The cross-entropy term is never computed with transformed jets and hence the classifier is fitted on the original distribution of the data.
The $\mathcal{L}_\mathrm{SCL}$ penalty term is only a measure of consistency; in contrast, under augmentation the whole training set moves.
Moreover, this penalty term is a distance between logits, whereas TV is computed between the softmax outputs; a shift applied to all the logits leaves the softmax unchanged but counts $\mathcal{L}_\mathrm{SCL}$ in full.
Thus, the penalty term bounds TV from above.
The weight $w$ represents the strength of the penalty term and is drawn log-uniformly from $[10^{-3}, 10]$, from a light regulariser to a term that dominates the loss.
This is fixed through hyperparameter optimisation and the $w$ that maximises the classification accuracy is picked.

\paragraph{Embedding.} 
A neural network with a symmetry invariance embedded into its architecture satisfies $f(Tx) = f(x)$ for every input, even before any training has taken place.
The symmetry-embedded neural networks studied here achieve this in two ways.
The first is to stack equivariant layers, whose outputs transform with their inputs, with an invariant readout at the end of the stack.
Every~equivariant layer propagates the transform on to the next such that a stack of them carries it to the readout, which removes it.
The second way is to read inputs that are invariants already.
For~example, a network that reads only the Minkowski products $p_i \cdot p_j$ of the constituents is invariant under the whole Lorentz group, since the group preserves every such product.
If fixed reference four-vectors are appended to such a network's inputs, e.g., the beam directions or a time direction, the network is left exactly invariant only under the subgroup that fixes them; this is because a transformation that moves a reference vector changes the products of this reference vector with the constituents, and through them the output.
Therefore, by using such reference vectors, a given model family can be given invariances with respect to different symmetries \cite{Spinner:2024hjm, Spinner:2025prg, Bogatskiy:2023nnw}.
Both~of these two ways described above make the output of the network independent of $T$.
Usually, the cost of embedding a symmetry invariance into an architecture moves from training to inference. 
This~kind of architecture does not have to learn the symmetry invariance anymore like in augmentation or SCL, but it expends more operations in computing its output.
Furthermore, the embedded architectures of the literature compute quantities between pairs of constituents, such as the invariants $p_i \cdot p_j$ themselves, and thus scale as~$N^2$.
The~symmetry-embedded models introduced in Sec.~\ref{sec:methods} are trained only in the baseline configuration.
We~do not add augmentations or SCL to such networks since this would obfuscate the study.

\clearpage

\section{Methods}
\label{sec:methods}

\subsection{The jet taggers}
\label{sec:jet_taggers}

Augmentation and SCL are used with five popular architectures from the FPGA jet-tagging literature:  a DeepSets model~\cite{Zaheer:2017wmg, Odagiu:2024bkp}, an MLP~\cite{Odagiu:2024bkp}, a JetFormer~\cite{Zheng:2026juf}, a Linformer~\cite{Laatu:2025xsw}, and JEDI-linear~\cite{Que:2025mhf}.
Using~these on an FPGA forces two design choices for the model implementations.
First, only \texttt{ReLU} activations are used. 
Second, whenever a pooling operation is required, the networks are limited to three options: summations, maximum, or the masked sum divided by the constant $N$.
This way, we keep to operations that an FPGA computes without lookup tables or per-jet divisions.
An exception is made for the JetFormer and the Linformer, which keep the softmax of their attention.

The symmetry-embedded architectures are invariant to transformations under a group by construction.
We implement LorentzNet~\cite{Gong:2022lye}, PELICAN~\cite{Bogatskiy:2022czk, Bogatskiy:2023nnw}, and L-GATr-slim~\cite{Spinner:2024hjm, Petitjean:2025zjf}, which are invariant under the full Lorentz group SO(1,3). 
PELICAN can append two four-vectors to the input data, representing the positive and negative beam directions; in this case PELICAN becomes invariant to SO(2) and to the reflections that keep the beam line.
Through the same mechanism, with a beam and a time reference vector, L-GATr-slim becomes invariant only to SO(2).
Additionally, we use LLoCa~\cite{Spinner:2025prg, Favaro:2025pgz}, which is invariant to the groups that its local frames are built on; here, we implement LLoCa with SO(2)$\times$SO(1,1), SO(1,3), SO(2), or SO(3)~frames.
The symmetry-embedded models described hitherto always take $[p_x, p_y, p_z, E]$ as input. 
Conversely, the vector neuron~\cite{deng2021vector} model detailed in Sec.~\ref{sec:vn} takes $[p_\mathrm{T}, \eta, \phi]$. 

The constituent-level results are benchmarked against the jet-level features.
The dataset contains 53 jet-level observables, e.g., N-subjettiness, energy correlation functions, and groomed masses.
An~MLP~and boosted decision trees (BDT)~\cite{Pedregosa:2011ork} are trained on this representation of the same jets. 
Furthermore, we also provide a benchmark for when the jet pseudorapidity $\eta$ is removed (52 features), since a tagger that is exact under the beam boost cannot see this feature. 
The jet-level feature results are compared with the constituent-level $N = 150$ case.

\subsection{Evaluation protocol}

Each architecture mentioned in Sec.~\ref{sec:jet_taggers} is trained for each $N=16,50,150$ constituent case. 
The~DeepSets, MLP, JetFormer, Linformer, and JEDI-linear are trained for each constituent representation: Cartesian $[p_x, p_y, p_z, E]$, cylindrical $[p_\mathrm{T}, \eta, \phi]$, and cylindrical-relative $[p_\mathrm{T}, \eta_\mathrm{rel}, \phi_\mathrm{rel}]$.
LorentzNet, PELICAN, L-GATr-slim and LLoCa are trained only on the Cartesian representation.
The hyperparameters of each architecture are hyperoptimised for maximum classification accuracy using Optuna's tree-structured Parzen estimator~\cite{Akiba:2019lwq} in 200 trials of 50 epochs.
The validation subset was used in this procedure to evaluate the classification accuracy; the test subset was kept untouched.
This hyperoptimisation procedure is done for each $N$, each representation, and each training regime.
The selected architectures then train for up to 200 epochs. 
We use an early stopping rule: if the validation accuracy does not improve by $10^{-4}$ in 100 epochs, the training is stopped. 
During the training, we also checkpoint on the maximum validation accuracy. 
We repeat this training six times: once on the record's own split (the main run) and once on each of five folds, which pool the 620\,000 training and validation jets and validate on a different fifth while training on the other four.
All six networks are tested on the full test split.
The tables show the mean and sample standard deviation over the five folds. 
Thus, we estimate the uncertainty of how a result varies with the jets that a network is trained on.
App.~\ref{app:ports} gives the search spaces and training settings, and App.~\ref{app:resources} the compute.

The symmetry-embedded models train in float32 with TensorFloat-32 (TF32) matrix products, except for the vector neurons and the top-tagging L-GATr-slim models of App.~\ref{app:top}, which train in full float32.
The other models train in mixed precision.
A~symmetry-embedded model is exact by construction, up to LLoCa's mass regulator; the TV probe measures the residual, which for L-GATr-slim is the rounding of its TF32 products and for LorentzNet and PELICAN$_\mathrm{Lorentz}$, at a TV of 0.03 to 0.08, persists in full float32; see Tab.~\ref{tab:probes_embedded}.
A PELICAN configuration was evaluated in full float32, since some of its checkpoints are ill-conditioned in TF32: the \texttt{hls4ml} PELICAN with beams at $N = 50$. 

\subsection{Evaluation metrics} 
\label{sec:eval_metrics}

Accuracy is always defined as the macro average of the class recalls. 
The exceptions are Sec.~\ref{sec:fpga} and Apps.~\ref{app:top} and~\ref{app:fpga}, which quote the share of correctly tagged jets to follow their references.
Each class is also scored individually by its log-odds against the rest and the following quantities are computed: an AUC, a background rejection $1/\varepsilon_\mathrm{B}$ at a signal efficiency $\varepsilon_\mathrm{S} = 30\,\%$~\cite{Kasieczka:2019dbj}, and a true-positive rate at false-positive rates of 1 and 10\,\%~\cite{Moreno:2019bmu} averaged over the classes.

The TV probe shown in Fig.~\ref{fig:routes} (top) draws one transform per test jet and group under a fixed seed. 
Therefore, the main run and the five folds of a configuration see the same transformed jets.
Then, TV from Eq.~\ref{eq:tv} is computed, averaged over the test jets.  
Additionally, App.~\ref{app:results} also tabulates flip rates and, at thresholds frozen on the clean scores, the retained share of each rejection and true-positive rate.

The cost of passing a jet through a network is counted on a fully occupied jet, at the respective~$N$.
We report both FLOPs and effective bit operations (EBOPs)~\cite{Sun:2024soe} at a uniform 8 bits: 64 per multiplication and 8 per addition, comparison or selection outside matrix-product accumulations. 
Softmax, transcendental functions, square roots, divisions by computed values, sorts, batch and layer normalisations are not counted in the EBOP estimation.
Thus, for the symmetry-embedded rows, this is a lower bound.
In Sec.~\ref{sec:fpga} we report all the FPGA-related quantities for the synthesised models.

\section{What invariance buys}
\label{sec:results}

The symmetry-embedded models are used to investigate which symmetry groups facilitate a better classification performance.
These models show what embedding a symmetry achieves.
Meanwhile, each symmetry-learning paradigm is measured against its own baseline.
The classification accuracy is measured for each model, to determine which of the three symmetry-learning methods improves performance the most.
Through this detailed study, we determine which symmetries are important for jet tagging and what is the best way to add this symmetry to a model.

\subsection{Which groups pay}
\label{sec:groups}

\begin{table}[t]
  \centering
  \footnotesize\setlength{\tabcolsep}{4pt}
  \sisetup{detect-weight}
\begin{tabular}{@{}ll S[table-format=2.2(2)] S[table-format=3.0(2)] S[table-format=2.2(2)] S[table-format=4.0(3)] S[table-format=2.2(2)] S[table-format=4.0(3)]@{}}
\toprule
& & \multicolumn{2}{c}{$N = 16$} & \multicolumn{2}{c}{$N = 50$} & \multicolumn{2}{c}{$N = 150$} \\
\cmidrule(lr){3-4} \cmidrule(lr){5-6} \cmidrule(lr){7-8}
Model & Exact groups & {Acc.\ (\%)} & {$1/\varepsilon_\mathrm{B}$} & {Acc.\ (\%)} & {$1/\varepsilon_\mathrm{B}$} & {Acc.\ (\%)} & {$1/\varepsilon_\mathrm{B}$} \\
\midrule
LorentzNet & SO(1,3) & 65.61(19) & 160(6) & 78.62(11) & 756(71) & 79.68(14) & 1026(135) \\
PELICAN & SO(2) & \bfseries 73.21(4) & \bfseries 371(11) & 82.75(14) & 2599(346) & \bfseries 84.11(11) & \bfseries 3432(300) \\
PELICAN$_\mathrm{Lorentz}$ & SO(1,3) & 65.71(11) & 157(3) & 79.85(13) & 1307(164) & 79.45(26) & 940(140) \\
L-GATr-slim & SO(2) & 72.62(10) & 308(14) & \bfseries 83.07(5) & \bfseries 2881(275) & 83.85(9) & 3418(538) \\
L-GATr-slim$_\mathrm{Lorentz}$ & SO(1,3) & 68.27(5) & 190(4) & 81.04(11) & 2097(317) & 81.65(7) & 1776(52) \\
LLoCa$_\mathrm{Lorentz}$ & SO(1,3) & 64.42(5) & 132(4) & 76.99(51) & 494(51) & 77.41(88) & 575(149) \\
LLoCa$_z$ & SO(2), SO(1,1) & 71.96(5) & 271(4) & 82.12(15) & 2552(509) & 82.94(10) & 2811(492) \\
LLoCa$_{\mathrm{SO}(2)}$ & SO(2) & 71.49(6) & 248(7) & 81.59(18) & 1755(326) & 82.51(18) & 2482(397) \\
LLoCa$_{\mathrm{SO}(3)}$ & SO(2), SO(3) & 67.44(7) & 155(4) & 80.33(15) & 1358(108) & 81.54(10) & 1856(45) \\
\midrule
Lifted vector neurons & SO(2), SO(1,1) & 71.99(2) & 275(3) & 81.97(4) & 2347(429) & 82.40(3) & 2337(394) \\
\midrule
BDT, 53 observables & {--} & {--} & {--} & {--} & {--} & 83.00(2) & 2458(217) \\
\bottomrule
\end{tabular}

  \caption{
  The symmetry-embedded models and the jet-level ceiling.
  Each model is listed with the groups it respects by construction and at $N = 16$, 50 and 150 input constituents; the vector neurons are exactly invariant under the beam boost only for massless constituents.
  The evaluation metrics of Sec.~\ref{sec:eval_metrics} are reported in this table. 
  The highest value of each column is in bold.
  The vector neurons are detailed in Sec.~\ref{sec:vn}.
  The performance ceiling is given by a BDT on the dataset's 53 jet-level observables.
  More metrics are presented in App.~\ref{app:results}.
  }
  \label{tab:embedded}
\end{table}

Tab.~\ref{tab:embedded} presents a summary of the results.
The SO(1,1) boost along the beam mildly improves accuracy.
LLoCa with SO(2)$\times$SO(1,1) frames leads LLoCa with SO(2) frames by 0.4 to 0.5 percentage points at every $N$.
Conversely, embedding the full Lorentz group costs accuracy, as the Lorentz variants show, including LLoCa$_\mathrm{Lorentz}$ with TV$\leq 0.005$.
A likely reason is that a Lorentz-invariant network can only use Lorentz invariants and thus loses the jet's frame, the constituents' $p_\mathrm{T}$ included.

In contrast, SO(2) and SO(1,1) embedded models keep this information and achieve higher accuracies, as shown by the L-GATr-slim, PELICAN, LLoCa$_\mathrm{SO(2)}$, LLoCa$_\mathrm{z}$, and vector neurons~in~Tab.~\ref{tab:embedded}.
The~SO(3) control behaves as expected: LLoCa$_\mathrm{SO(3)}$ is lower in accuracy than~LLoCa$_\mathrm{SO(2)}$.
The~full Lorentz group result of the L-GATr-slim pair comes with one caveat: its Lorentz twin was trained and evaluated with TF32 products and depends on their rounding.
If L-GATr-slim$_\mathrm{Lorentz}$ is evaluated in full float32, the same checkpoints fall to 20\%, 44\% and 41\% accuracy, while their TV under the beam groups and SO(3) falls from 0.04--0.10 to about $10^{-3}$.
This row in Tab.~\ref{tab:embedded} therefore breaks its group by an unmeasured amount, its accuracy likely overstates what an exact network reaches, and the cost read off this pair is a lower bound.
The SO(2) row depends on TF32 too: in full float32 it loses 0.7 to 1.1 points, more than its lead over PELICAN at $N = 50$. 

\subsection{The price of learning a symmetry}
\label{sec:learning}

\begin{figure}[t]
  \centering
  \includegraphics{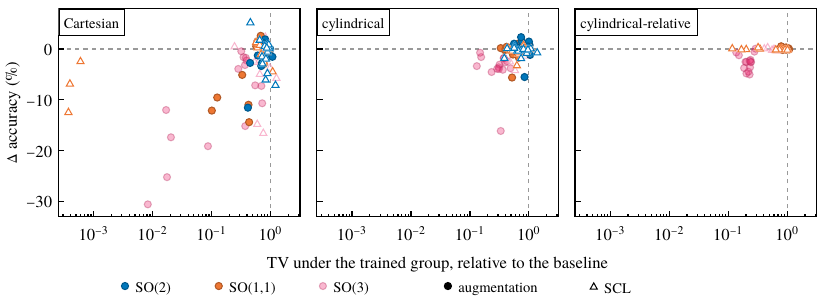}
  \caption{
  The effect of learning a symmetry, given the Cartesian, cylindrical, and cylindrical-relative input constituent representations described in Sec.~\ref{sec:data}.
  Each point is one regime of one of the five architectures at one $N$.
  The $x$-axis is the paired TV under the trained group, divided by that of the same architecture's baseline, and the $y$-axis the change in accuracy from that baseline, both as fold means.
  SO(2) is not depicted for cylindrical-relative, since this representation is SO(2) invariant by construction.
  The points are tabulated in App.~\ref{app:results}.
  }
  \label{fig:regimes}
\end{figure}

Learning a symmetry lowers the TV under the trained group, but rarely increases model accuracy. 
Fig.~\ref{fig:regimes}~summarises the results of the augmentation and SCL procedures on the five models~of~Sec.~\ref{sec:jet_taggers}.
Notice as well that a model trained this way never reaches exact invariance without collapse.
The~cylindrical-relative feature set is invariant to SO(2) about the beam by construction.
Furthermore, an SO(1,1) boost along the beam moves the cylindrical-relative features only through the masses of the jet and its constituents; therefore, baselines on this representation already have a TV of 0.003 to 0.010 under SO(1,1).
Learning the boost in this case moves each model's accuracy in a range between $-0.2$ and $+0.5$ points.
The control group shows the difference between augmentation and SCL. 
Augmentation under SO(3) cuts the TV to 0.14--0.29 of the baseline's and costs up to 5 points in accuracy, whereas the SCL cuts it to 0.32--0.88 and moves accuracy between $-0.2$ and $+0.5$ points.

The baseline models are far from invariant if given the Cartesian or cylindrical input representations.
For these inputs, learning SO(2) or the boost lowers the median TV by only 12\% to 46\%, depending on the paradigm, the group, and the representation.
Moreover, for 18 of the 240 points of Fig.~\ref{fig:regimes}, across the three representations, trying to learn the symmetry raises TV.
Augmentation under SO(3) costs up to 30.6 points in accuracy; the SO(2) and SO(1,1) symmetries cost up to 14.4 points under augmentation and 12.3 under the SCL.
Gains above one point in accuracy occur in 15 cases, all on the Cartesian or cylindrical~inputs. 
The~largest gain is $+5.4$ points for the Linformer with the SCL under SO(2) on the Cartesian set at~$N = 150$. 
Only seven regimes bring the TV below 5\% of the baseline's, all on the Cartesian set, and each pays for it in accuracy: augmentation under SO(3) of DeepSets, JetFormer, and JEDI-linear, at a cost of 12.0 to 30.6 points in accuracy, and the SCL under the boost of JetFormer at every $N$, which reaches a TV below $10^{-4}$ and loses 2.3 to 12.3 points. 

We notice that these models with low TV seem to learn invariance by discarding information rather than learning the symmetry.
At equal hyperparameter optimisation effort, augmentation is the stronger route to invariance under the boost and SO(3), and level with the SCL under SO(2).
The~SCL~route is the weaker route but costs less accuracy.
Under the SO(1,1) beam boost on the Cartesian and cylindrical representations, augmentation lowers the median TV by 35\% to 46\% and the SCL by 21\% to 23\%; under SO(3), on all three sets, augmentation lowers it by 65\% to 77\% and the SCL by 25\% to 33\%.
The SCL's worst losses are $-6.9$, $-12.3$ and $-16.4$ points under SO(2), the boost and SO(3), against augmentation's $-11.5$, $-14.4$ and $-30.6$.
Since the hyperparameter search tunes the SCL weight $w$ from Eq.~\ref{eq:scl} for accuracy alone, it presumably settles on a penalty too light to properly enforce invariance under the group.

\begin{figure}[t]
  \centering
  \includegraphics{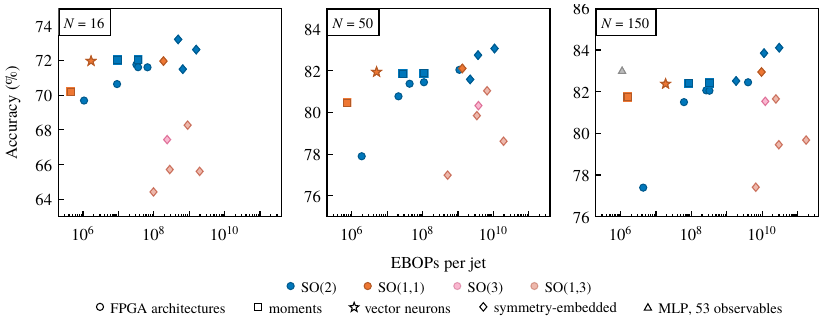}
  \caption{
  Classification accuracy against cost of inference per jet.
  The shown accuracy is the mean across~$k$-folds. 
  The inference cost per jet is measured in effective bit operations (EBOPs) under the assumption that every weight and activation is quantised to 8 bits and the jet is fully occupied at $N=16,50,150$. 
  The FPGA architectures ($\circ$) are the five introduced in Sec.~\ref{sec:jet_taggers} that use the cylindrical-relative input representation.
  The moments ($\square$) models and the vector neurons ($\star$) are detailed in Sec.~\ref{sec:vn}. 
  The symmetry-embedded models ($\diamond$) are the ones from Tab.~\ref{tab:embedded}.
  We~also show an MLP trained on the 53 jet-level observables ($\triangle$); in this case, the shown EBOPs do not include computing the 53 observables.
  For the symmetry-embedded models, the reported EBOPs are a lower bound.
  }
  \label{fig:cost}
\end{figure}

Fig.~\ref{fig:cost} shows how accuracy saturates while the EBOPs grow by more than five orders of magnitude.
The five FPGA architectures on the cylindrical-relative features spend $10^6$ to $4 \times 10^9$ EBOPs per~jet.
PELICAN or L-GATr-slim, the most accurate model at each $N$, gains 1.0 to 1.7 points over the best FPGA architecture, but consumes 8 to 15 times more EBOPs.
The models that are exact under the Lorentz group spend $10^8$ to $2 \times 10^{11}$ EBOPs and sit at 0.8 to 7.3 points below the best of the five. 
In~App.~\ref{app:top},~we~repeat all these measurements on a top-tagging dataset; the qualitative findings transfer.

\subsection{Data representation is important}
\label{sec:coordinates}

The choice of input representation affects the performance of a tagger more than any of the three paradigms described in Sec.~\ref{sec:routes}. 
At the same $N$, FPGA architectures are 5.0 to 23.7 points more accurate on the cylindrical-relative feature set than on the Cartesian one, and 0.3 to 20.0 points more accurate than on the cylindrical one. 
Additionally, the choice of architecture matters far less on the cylindrical-relative representation: the most and least accurate of the five FPGA architectures differ by 2.1, 4.1 and 5.1 points at $N = 16, 50$ and 150, whereas on the cylindrical set they differ by 10.9 to 20.2 points and on the Cartesian set by 11.7 to 13.7. 
JetFormer is the exception, at 0.3 to 0.7 points behind its relative-coordinate accuracy on the cylindrical set, presumably because its attention can form the angular differences itself. 
The symmetry-embedded models support this intuition: they take the Cartesian set as input and achieve good accuracies, presumably because their architecture computes the invariants that the cylindrical-relative coordinates already facilitate.
However, the measured TV separates the two model classes.
Under the boost along the beam, the five FPGA models on cylindrical-relative give a TV of 0.003 to 0.010, below PELICAN, L-GATr-slim, and LLoCa$_\mathrm{SO(2)}$.

The Cartesian and cylindrical representations are also harder to train on.
In our study, we trained the FPGA architectures in 315 configurations: five architectures, three representations, three values of $N$ and seven training regimes.
Across the five folds, the standard deviation of the accuracy exceeds 2 points in 43 of the 315 configurations, all on the Cartesian and cylindrical representations. 
The least stable baseline is JetFormer's on $[p_x, p_y, p_z, E]$ at $N = 150$, $70.1 \pm 13.1\%$; the Linformer's SO(3) augmentation on the cylindrical set at $N = 150$ reaches $61.1 \pm 19.2\%$.

\subsection{Jet observables ceiling}
\label{sec:ceilings}

We train a BDT and an MLP on the 53 jet-level observables that the \texttt{hls4ml} dataset provides \cite{Pierini:2020zenodo}.
The BDT reaches 83.00\% accuracy while the MLP reaches 83.03\%.
Furthermore, a tagger that is exact under the beam boost cannot see the total jet $\eta$.
Thus, we remove $\eta$ from the dataset and train the two models on the 52 jet-level observables; they achieve 82.90\% and 82.96\% accuracy,~respectively. 
PELICAN~and L-GATr-slim surpass the 53-observable BDT of Tab.~\ref{tab:embedded} by 1.1 and 0.85 points. 
Meanwhile, LLoCa with SO(2)$\times$SO(1,1) frames matches it, and every other model of Tab.~\ref{tab:embedded} and every one of the five FPGA architectures sits below it.
However, these 53 observables are not available at Level-1~\cite{Zabi:2020gjd}. 
They are too slow to compute there: the two reclusterings needed for some of the observables would take up to tens of microseconds and more than $10^6$ EBOPs.
Hence, this ceiling is a reference only.

\section{Lifted Vector Neurons}
\label{sec:vn}

The previous section provides two main insights into the use of symmetries for trigger jet tagging.
First, SO(2) rotations about the beam and SO(1,1) boosts along it are useful symmetries to have; conversely, embedding the full Lorentz group SO(1,3) negatively impacts jet tagger performance.
Second, the data representation should encode angles measured relative to a direction inside the jet, instead of Cartesian momenta or absolute angles.
The cylindrical-relative feature representation $[p_\mathrm{T}, \eta_\mathrm{rel}, \phi_\mathrm{rel}]$ is manifestly SO(2) invariant about the beam axis and, up to the masses of the jet and its constituents, SO(1,1) invariant along it. 
We~observe~that~learning~a symmetry on this representation cannot significantly improve performance.
Furthermore, a jet tagger that can realistically be deployed in the trigger must forgo the $O(N^2)$ pair operations and transcendental functions that existing symmetry-embedded architectures exhibit.
In~this section, we draw from the lessons of Sec.~\ref{sec:results} to build a performant symmetry-embedded model that is deployable in the trigger. 
This architecture is based on the vector neurons of Ref.~\cite{deng2021vector}.

\subsection{Architecture design}

\begin{figure}[t]
  \centering
  \includegraphics[width=\linewidth]{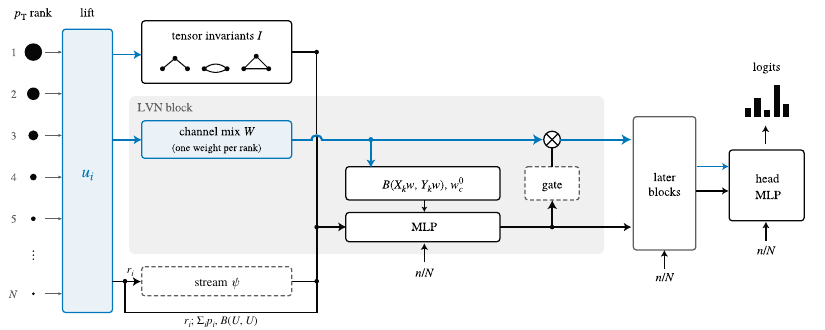}
  \caption{
  The lifted vector neuron architecture.
  The constituents, in $p_\mathrm{T}$ order, are lifted to $u_i$ as in Eq.~\ref{eq:lift}.
  The~quantities that transform with the relevant groups are depicted in blue, e.g., $u_i$.
  The quantities that are invariant to the relevant groups are depicted in black, e.g., the tensor invariants $I$.
  Notice that the bilinear form $B$ of Eq.~\ref{eq:form} computes invariants.
  The quantities computed in the lifted vector neuron block are detailed in Eq.~\ref{eq:block}.
  The~tensor invariants $I$ of Eq.~\ref{eq:tensor} and the stream of Eq.~\ref{eq:stream} represent the scalars $s$ that the model uses.
  The~multiplicity of the jet $n/N$ is used both in the block MLP and in the head MLP.
  The dashed lines and the later blocks represent parts of the network that are not used in its quantised design of Sec.~\ref{sec:fpga}.
  }
  \label{fig:vn}
\end{figure}

We assume that our algorithm receives $[p_\mathrm{T},\eta,\phi]$ as input \cite{Zabi:2020gjd} from which we compute the lift
\begin{equation}
  u_i = p_i\,(1,\ \eta_i,\ \phi_i,\ \eta_i^2 + \phi_i^2),
  \label{eq:lift}
\end{equation}
where $p_i$ is the $p_\mathrm{T}$ of constituent $i$ in units of 20\,GeV and the angles $(\eta_i, \phi_i)$ are measured from the leading constituent.
Fig.~\ref{fig:vn} shows how this lifted representation is used in our network.
The lifts enable the bilinear form
\begin{equation}
  B(u, u') = u^\top G\, u', \qquad G_{03} = G_{30} = 1, \quad G_{11} = G_{22} = -2,
  \label{eq:form}
\end{equation}
with every other entry of $G$ set to zero, such that $B(u_i, u_j) = p_i p_j \Delta R_{ij}^2$.
Hence, $B$ and $p_i$ are preserved under shifts and rotations of the $(\eta, \phi)$ plane, since these act on $u_i$ by linear maps.

Each lifted vector neuron (LVN) block takes a list of vectors $v_c$ and a list of scalars $s$ as input.
We~assume that the input constituents are sorted by decreasing $p_\mathrm{T}$~\cite{Zabi:2020gjd}; the vectors of the first block are the lifts in $p_\mathrm{T}$ order, $v_c = u_c$.
Every later vector is a linear combination of the lifts with invariant coefficients, such that it transforms as a lift.
A lifted vector neuron block computes
\begin{equation}
    w_c = \textstyle\sum_{c'} W_{cc'}\, v_{c'}, \quad
    s' = \mathrm{MLP}\bigl(s,\ B(X_k w, Y_k w),\ w_c^0,\ n/N\bigr), \quad
    v'_c = \hat\sigma\bigl((\Lambda s' + \lambda)_c\bigr)\, w_c,
  \label{eq:block}
\end{equation}
where $X_k w$ and $Y_k w$ are learned combinations of the channels $w_c$, $w_c^0$ is the first component of $w_c$, $n$~is the number of real constituents, $\hat\sigma$ is a hard sigmoid, $\Lambda$ and $\lambda$ are learned weights and biases, and $k$ indexes the forms.

The mixing matrix $W$ acts only on the channel index $c$ and therefore it commutes with every map that preserves $B$~\cite{deng2021vector}.
The gate scales each channel as a whole to compute $v'_c$.
In the first block, there are $N$ channels, each represented by a lift $u_i$, so $W$ is a matrix with one weight per $p_\mathrm{T}$ rank~constituent.
Moreover, the scalars $s$ are represented by $p_i$ and $B(u_i, U)$ for every rank, and $\sum_i p_i$ and $B(U, U)$ for the whole jet, where $U = \sum_i u_i$.
Every later block is residual: it adds its input scalars and vectors to its outputs $s'$ and $v'_c$.
The head MLP reads the scalars of the last block, the forms, the first components of the forms' vectors, and the multiplicity, to return the class logits.

The stream $\psi$ branch is the JEDI-linear~\cite{Que:2025mhf} network,
\begin{equation}
  \begin{aligned}
    &\psi =\textstyle\sum_i \mathrm{ReLU}\bigl(Q_1 h_i + Q_2 \sum_j h_j + q\bigr), \\
    &h_i = \mathrm{ReLU}\bigl(Q_0\, r_i + q_0\bigr), \qquad r_i = \bigl(p_i, B(u_i, U)\bigr),
  \end{aligned}
  \label{eq:stream}
\end{equation}
with learned weights $Q$, biases $q$, and sums over the real constituents.
Additionally, the tensor invariants branch computes
\begin{equation}
  \begin{aligned}
    I_\mathrm{path} &= \textstyle\sum_{ijl} a_i c_j b_l\, p_i p_j p_l\, \Delta R_{ij}^2 \Delta R_{jl}^2, \\
    I_\mathrm{edge} &= \textstyle\sum_{ij} c_i d_j\, p_i p_j\, \Delta R_{ij}^4, \\
    I_\mathrm{tri} &= \textstyle\sum_{ijl} c_i d_j f_l\, p_i p_j p_l\, \Delta R_{ij}^2 \Delta R_{jl}^2 \Delta R_{li}^2,
  \end{aligned}
  \label{eq:tensor}
\end{equation}
with learned weights $a$, $b$, $c$, $d$, and $f$ over the ranks.
These tensor invariants $I$ are none other than the $\beta = 2$ energy flow polynomials of the two-edge path, the doubled edge, and the triangle~\cite{Komiske:2017aww}, with a learned weight per rank on each vertex.
They cost $O(N)$ as contractions of moment tensors~\cite{Komiske:2019asc}: with $\hat u_i = (1,\ \eta_i,\ \phi_i,\ \eta_i^2 + \phi_i^2)$, the lift without its $p_\mathrm{T}$, $M = \sum_i c_i u_i \hat u_i^\top$, $M'$ and $M''$ alike with $d$ and $f$, and $X = \sum_i a_i u_i$ and $Y = \sum_i b_i u_i$, they are $X^\top G M G Y$, $\mathrm{tr}(G M G M')$, and $\mathrm{tr}(G M G M' G M'')$.
The~LVN consists of multiply-adds, ReLU, the hard sigmoid and comparisons alone, with no logarithm, square root, softmax, or per-jet division.
The initial inputs are $(p_\mathrm{T}, \eta, \phi)$, the working representation available in the High-Luminosity LHC trigger~\cite{Zabi:2020gjd}; before its first block, the network sorts the constituents by $p_\mathrm{T}$, subtracts the angles of the leading constituent from those of every other, and wraps $\phi$.

The LVN's logits are invariant under shifts, rotations, and reflections of the $(\eta, \phi)$ plane, as well as under permutations of the constituents through sorting by $p_\mathrm{T}$.
A rotation about the beam shifts every $\phi$ by one angle, and a boost along the beam shifts the $\eta$ of every massless constituent by one amount.
Thus, the logits are exact under the rotation for any constituent and under the boost for massless ones.

The invariance of the LVN is measured.
We obtain the following TVs: $\approx 10^{-6}$ under rotations about the beam and $2 \times 10^{-4}$, $2.4 \times 10^{-3}$, and $2.7 \times 10^{-3}$ under the beam boost at $N = 16$, 50, and 150.
In~comparison, DeepSets on $[p_\mathrm{T}, \eta_\mathrm{rel}, \phi_\mathrm{rel}]$ gives TVs of $4.2 \times 10^{-3}$ to $5.1 \times 10^{-3}$ under the boost.
The LVN's residual under the boost is presumably due to the constituents' small masses, which the boost shifts in rapidity, not in $\eta$.
This exactness belongs to the architecture: a shift of the plane acts on every lift linearly and preserves $G$, so the logits do not depend on the reference point, and the leader is subtracted only to wrap $\phi$.
The architecture is also invariant to rotations of the $(\eta, \phi)$ plane about the leader, which mix $\eta$ with $\phi$ and are not a symmetry of the data.
The ``gate'' in Fig.~\ref{fig:vn} replaces the non-linearity of the original vector neurons, which divides by the length of a learned direction~\cite{deng2021vector}. 
The form $B$ can send that length to zero, whereas scaling whole channels by invariant scalars keeps them equivariant~\cite{weiler2018steerable}.
The LVN is not IRC safe: a collinear splitting changes the ranks that the weights per rank read, while a soft constituent changes $n/N$ and, through its biases, the stream $\psi$.

\subsection{Jet moments disambiguation}

\begin{table}[t]
  \centering
  \footnotesize\setlength{\tabcolsep}{4pt}
  \begin{tabular}{@{}ll S[table-format=2.2(2)] S[table-format=3.0(2)] S[table-format=2.2(2)] S[table-format=4.0(3)] S[table-format=2.2(2)] S[table-format=4.0(3)]@{}}
\toprule
& & \multicolumn{2}{c}{$N = 16$} & \multicolumn{2}{c}{$N = 50$} & \multicolumn{2}{c}{$N = 150$} \\
\cmidrule(lr){3-4} \cmidrule(lr){5-6} \cmidrule(lr){7-8}
Model & Exact groups & {Acc.\ (\%)} & {$1/\varepsilon_\mathrm{B}$} & {Acc.\ (\%)} & {$1/\varepsilon_\mathrm{B}$} & {Acc.\ (\%)} & {$1/\varepsilon_\mathrm{B}$} \\
\midrule
DeepSets & SO(2) & 70.64(15) & 193(9) & 80.78(9) & 1333(112) & 81.50(7) & 1638(193) \\
DeepSets + moments & SO(2) & 72.02(5) & 277(2) & 81.86(6) & 1997(157) & 82.40(2) & 2281(171) \\
JEDI-linear & SO(2) & 71.61(10) & 246(5) & 81.45(8) & 1704(96) & 82.05(6) & 1888(288) \\
JEDI-linear + moments & SO(2) & 72.04(8) & 280(7) & 81.88(4) & 1919(147) & 82.42(2) & 2178(191) \\
\midrule
Moments only MLP & SO(2), SO(1,1) & 70.19(8) & 223(6) & 80.46(8) & 1528(115) & 81.75(5) & 1883(59) \\
Lifted vector neurons & SO(2), SO(1,1) & 71.99(2) & 275(3) & 81.97(4) & 2347(429) & 82.40(3) & 2337(394) \\
\bottomrule
\end{tabular}

  \caption{
  The moment test.
  DeepSets and JEDI-linear are given the $[p_\mathrm{T}, \eta_\mathrm{rel}, \phi_\mathrm{rel}]$ representation as input, both without and with the shift-invariant angular moments. 
  The control uses the moments only and the multiplicity.
  Acc.\ and $1/\varepsilon_\mathrm{B}$ as in Tab.~\ref{tab:embedded}, with the $k$-fold uncertainties in parentheses.
  }
  \label{tab:moments}
\end{table}

The accuracy of LVNs surpasses DeepSets and JEDI-linear on $[p_\mathrm{T}, \eta_\mathrm{rel}, \phi_\mathrm{rel}]$, as shown in Tab.~\ref{tab:moments}. 
The LVN architecture receives forms and tensor invariants as input, which are moments of a jet with learned weights over the ranks. 
We test whether giving these moments as input to DeepSets or JEDI-linear recovers the performance difference between them and LVNs.
Additionally, a control MLP gets only the moments and the multiplicity.

The moments are defined as follows.
For a weighting $w$ of the ranks, we have $\sum_i w_i p_i$, the pair sum $B(U_w, U_w)$ with $U_w = \sum_i w_i u_i$, and the three invariants of Eq.~\ref{eq:tensor} with every weight set to~$w$.
We perform a special hyperparameter search that chooses between uniform weights, giving the unnormalised $\beta = 2$ energy flow polynomials, and a set of 25 moments, 20 of them non-zero, that adds those of the leading 1, 2, 4, and 8 constituents.
Otherwise, the hyperparameter optimisation and training procedure of Sec.~\ref{sec:methods} is followed.
The DeepSets and JEDI-linear networks are SO(2) invariant through their input coordinates. 
The control MLP is also invariant to the beam boost for massless constituents, since the boost moves the $\eta_\mathrm{rel}$ used by the other two.

By using the moments, DeepSets gains 1.4, 1.1, and 0.9 points in accuracy at $N = 16$, 50, and 150, respectively. 
This matches the LVN's lead over it at $N = 16$ and 150 and falls 0.11 points short at $N=50$. 
In contrast, JEDI-linear gains 0.4 points at every $N$. 
With the moments, DeepSets and JEDI-linear both sit within 0.11 points of the LVN at every $N$. 
The only significant differences that exceed the uncertainties are at $N = 50$.
Therefore, we infer that the LVNs outperform the DeepSets and JEDI-linear models because they form the moments, which the latter networks do not learn from the same constituents.
Additionally, the~lifted~vector neurons are within 0.1 points of the best models in the five cylindrical-relative FPGA architectures  at $N = 50$ and 150 and 0.23 points above them at $N = 16$. 
Exactness under the boost does not give a definite advantage here, since $\eta_\mathrm{rel}$ is nearly boost-invariant already; the small gain it can bring shows on the Cartesian inputs of the LLoCa pair in Sec.~\ref{sec:groups}.
Finally, the moments carry most of the information: the moments only MLP, at 1/20 to 1/40 of the EBOPs of DeepSets, comes within 0.45 points of DeepSets at every $N$. 

\subsection{Cheaper but worse}

The best PELICAN and L-GATr-slim models give better classification accuracy than LVNs by~1.1~to~1.7 points.
However, the cost of these models is 290$\times$ to 2200$\times$ the EBOPs of the LVNs.
LLoCa with SO(2)$\times$SO(1,1) frames matches the LVN at $N = 16$ and leads it by 0.15 and 0.55 points at $N = 50$ and 150, at 110$\times$ to 510$\times$ the latter's EBOPs.  
A way to increase the performance of the LVNs is to add logarithmic pair features to their architecture.
These are the logarithms of each pair's angular distance, relative transverse momentum, momentum fraction, and invariant mass~\cite{Qu:2022mxj}.
A branch over the 120 pairs of the 16 hardest constituents, that computed logarithmic pair features, gained 0.44, 0.18 and 0.23 points at $N = 16$, 50 and 150.
Such a branch is intentionally left out of the LVN: logarithms are transcendental and pairs are expensive on FPGA.

\section{Lifted Vector Neurons on FPGA}
\label{sec:fpga}

The lifted vector neurons architecture of Sec.~\ref{sec:vn} is optimised for FPGA deployment in this section.
The LVN is quantised, compiled into a circuit, and implemented; the result is compared with our port of the JEDI-linear design of Ref.~\cite{Que:2025mhf}.
This comparison shows what an architecture that is exact by construction costs in accuracy and in FPGA resources against the published design, on equal inputs.
To~this~end, every design is picked to fit a latency budget of 100\,ns.

\subsection{Training and synthesis}
\label{sec:fpga_training}
The LVN and JEDI-linear networks are trained with \texttt{HGQ2}: the Keras~3 implementation of the original high-granularity quantisation (\texttt{HGQ})~\cite{Sun:2024soe}.
Thus, every weight and activation is rounded to a fixed-point number whose bit width is itself trained to minimise a penalty $\beta$ times the total EBOPs of the network.
We~follow the training recipe of JEDI-linear from Ref.~\cite{Que:2025mhf}: 7000 epochs, in which $\beta$ rises from $2 \times 10^{-8}$ to $3 \times 10^{-6}$, such that the EBOPs of the network are minimal by the end of the training.
The~JEDI-linear network is trained from scratch; conversely, the quantised LVN is fine-tuned from a floating-point network of the same architecture.
The LVN architecture consists of one block, no gate or stream, and a head with a single hidden layer of 32 units, as shown in Fig.~\ref{fig:vn} by dropping the dashed line elements.
The~fine-tuning runs at a learning rate of $10^{-3}$ instead of JEDI-linear's $3 \times 10^{-3}$.
We~save a checkpoint at every epoch for both the LVN and JEDI-linear trainings.

During training, \texttt{HGQ2} looks at the latest batch and decides how many integer bits to assign to each value computed by the network.
If a validation jet produces a value beyond what the network can represent, the value wraps around to the opposite end of that range.
Training a network in this way makes the validation accuracy logged during training unreliable as a predictor of performance. 
We therefore re-evaluate each candidate checkpoint on the validation jets after choosing its integer bits from the whole training split instead of the last batch. 
We then drop the checkpoints whose training accuracy has fallen below 95\% of the run's best. 
Finally, among the checkpoints that \texttt{alkaid} estimates under 100\,ns, the highest validation accuracy one is selected.

The \texttt{alkaid} compiler~\cite{Sun:2026qja} turns a checkpoint into a register-transfer-level (RTL) circuit and estimates its latency as its clock cycles times 5\,ns. 
AMD's Vivado 2025.2 then implements the circuit out of context on a Virtex UltraScale+ VU13P FPGA at a 5\,ns clock target.
For each of our designs, \texttt{alkaid}'s emulation of the circuit reproduces the Keras network's logits bit for bit on all 260\,000 test jets; a Verilator co-simulation of the RTL matches on 1000.
The reported latency is the number of cycles times Vivado's achieved period, which misses 5\,ns by up to 0.43\,ns in six designs of Tab.~\ref{tab:fpga} and by more in the two marked with a dagger (Tab.~\ref{tab:fpga_designs}).

JEDI-linear and LVNs are compared under two different input settings.
In the full-axis setting, as in Ref.~\cite{Que:2025mhf}, the angles are measured from the full jet's axis, which carries information from beyond the $N$ kept constituents; the LVN reads the leader's offset from that axis as two more scalars; \texttt{HGQ2} is used to train the bit widths of the inputs.
In the trigger setting, the angles are measured from the $N$ kept constituents, from their axis for JEDI-linear and from the leading constituent for the LVN; the inputs have the fixed bit widths expected in the Level-1 trigger~\cite{Zabi:2020gjd}.
Both designs take $p_\mathrm{T}$-sorted rows with relative angles prepared upstream, as the published design does.

In the full-axis setting, our port of JEDI-linear reproduces the published designs of Table~II of Ref.~\cite{Que:2025mhf} within 0.6 points in accuracy: fold means, at $N = 50$ and 150 against the published $N = 64$ and 128 designs when picked at their EBOPs. 
See App.~\ref{app:fpga} for more details.

\begin{table}[t]
  \centering
  \footnotesize\setlength{\tabcolsep}{3.3pt}
  \begin{tabular*}{\linewidth}{@{\extracolsep{\fill}}ll S[table-format=2.2(2)] S[table-format=2.2(2)] S[table-format=2.0] S[table-format=3.0] S[table-format=3.0] S[table-format=3.0] S[table-format=4.0]@{}}
\toprule
& & \multicolumn{2}{c}{Acc.\ (\%)} & \multicolumn{2}{c}{Lat.\ (ns)} & \multicolumn{2}{c}{LUT (k)} & {DSP} \\
\cmidrule(lr){3-4} \cmidrule(lr){5-6} \cmidrule(lr){7-8} \cmidrule(l){9-9}
$N$ & Inputs & {JEDI} & {LVN} & {JEDI} & {LVN} & {JEDI} & {LVN} & {LVN} \\
\midrule
16 & full axis & 73.87(4) & 72.91(4) & 80 & 90 & 149 & 137 & 517 \\
 & trigger & 71.45(6) & 71.61(7) & 86 & 88 & 174 & 100 & 796 \\
\addlinespace
50 & full axis & 81.60(9) & 81.80(3) & 92 & 95 & 221 & 195 & 1547 \\
 & trigger & 81.36(11) & 81.79(5) & 81 & 97 & 197 & 212 & 1617 \\
\addlinespace
150 & full axis & 81.99(6) & 82.21(5) & 82 & 127{$^\dagger$} & 154 & 354 & 2493 \\
 & trigger & 81.64(17) & 82.19(4) & 79 & 132{$^\dagger$} & 164 & 359 & 2393 \\
\bottomrule
\end{tabular*}

  \par\smallskip
  {\raggedright $^\dagger$Placed under 100\,ns by \texttt{alkaid}'s latency estimate; Vivado measures it over 100\,ns.\par}
  \caption{
  The quantised lifted vector neuron (LVN) and JEDI-linear~\cite{Que:2025mhf} designs on the VU13P FPGA, under the full-axis and trigger input settings of Sec.~\ref{sec:fpga_training}.
  Each design is the most accurate of its training under 100\,ns, as estimated by \texttt{alkaid}.
  Acc.: share of correctly tagged test jets, mean over the five folds with the sample standard deviation in the last digits; latency, LUTs and DSPs are those of the model trained on the dataset's own split; JEDI-linear uses no DSPs.
  }
  \label{tab:fpga}
\end{table}

\subsection{Exactness at comparable cost}
The results of the JEDI-linear and LVN comparison are shown in Tab.~\ref{tab:fpga}. 
We design our networks for a latency budget of 100\,ns, consistent with the jet tagging on FPGA literature~\cite{Odagiu:2024bkp, Que:2022kmo, Sun:2025ssy, Que:2025mhf, Laatu:2025xsw, Zheng:2026juf, Wang:2026lqb}.
At~$N = 16$ and 50 their accuracies lie within one point: JEDI-linear leads only with the full axis at $N = 16$, and the LVN is only slightly better in every other case. 
The LVN is closer to the latency budget limit because its network is deeper at 18 to 20 clock cycles, against JEDI-linear's 16 to 17.

The LVN architecture adds exactness, not accuracy.
It is the first model to incorporate all the relevant data symmetries and be synthesised on an FPGA, while meeting latency and resource constraints.
On the trigger inputs it is invariant by construction under SO(2) rotations about the beam and, for massless constituents, SO(1,1) boosts along it, up to one step of its input words.
Meanwhile, on the full-axis inputs it is only SO(2) invariant, since its leader constituent offset from that axis moves under the boost through the jet mass, as $\eta_\mathrm{rel}$ does.
On relative coordinates, exactness under the boost bought little accuracy, as shown in Sec.~\ref{sec:vn}.
The LVN on the trigger words offers it as a guarantee of the architecture; JEDI-linear would hold both groups on leader-relative angles through its inputs alone.
The DSPs price the products behind the forms and the moments, which the full-axis LVN pays too.

The Vivado measurement reports a value over the latency budget at $N = 150$. The LVN's depth is flat in $N$, but its size grows.
Meanwhile, \texttt{alkaid}'s estimate places these larger sizes under 100\,ns and hence these larger LVNs are picked by our selection procedure.
The only LVN design that we found under 100\,ns, as reported by Vivado, reaches 80.54\%, below both JEDI-linear designs at $N = 150$.

The hardware comparison transfers across datasets.
Retrained on the top-tagging dataset~\cite{Kasieczka:2019zenodo} at $N = 100$, the LVN leads by 0.1 to 0.2 points for 1679 and 2144 DSPs, at 92 and 107\,ns against JEDI-linear's 85 and 104\,ns.
See more details in App.~\ref{app:top}.

\section{Limitations}
\label{sec:limitations}

This study is scoped by the benchmark it shares with the trigger jet-tagging literature.
The \texttt{hls4ml} dataset, popular in the trigger jet-tagging literature~\cite{Duarte:2018ite, Moreno:2019bmu, Odagiu:2024bkp, Que:2025mhf, Laatu:2025xsw, Zheng:2026juf}, fixes the conditions under which FPGA taggers are compared but does not simulate the conditions of the Level-1 trigger.
The~\texttt{hls4ml}~dataset used here has no pile-up, Level-1 reconstruction, or thresholds, and moreover no trigger rates or efficiencies.
A relatively new dataset that adds some of these elements is COLLIDE-2V~\cite{Moreno:2025collide2v}.
A~study~on this latter dataset is outside the scope here and is left for future work.

The reported EBOPs favour the expensive models. 
The symmetry-embedded models run in float32, but their cost is computed at 8 bits without including their transcendental functions.
Additionally, the EBOPs estimated for the jet-level observables leave out the latency of the reclusterings they need~\cite{Coleman:2017fiq}, and Fig.~\ref{fig:cost} leaves out the observables' cost altogether.
Thus, the cost gaps of Sec.~\ref{sec:results} are conservative.

On hardware, the LVN meets the 100\,ns budget at $N = 16$ and 50, where such a tagger would operate.
The latency budget is exceeded at $N = 150$.
The accuracy gap to the best symmetry-embedded models lies at least partly in their per-pair non-linearities, see Sec.~\ref{sec:vn}.
Such structures do not fit the 100\,ns budget at the constituent counts studied here.

\section{Conclusion and outlook}
\label{sec:conclusion}

We determined which symmetry invariances are productive for a jet tagger to have and how it should attain them.
The input feature representation matters more than how a symmetry is learned.
Angles~measured from the jet axis already respect rotations about the beam and boosts along it.
Learning either of these symmetries on these features changes the accuracy by at most 0.6 points.
Learning a symmetry never reaches exactness without a collapse; augmentation is the stronger route and the SCL the gentler.
Imposing an SO(3) rotation of the full momentum costs accuracy, as expected since this is not a symmetry present in the data.
Embedding an SO(1,1) boost along the beam axis improves the accuracy by up to 0.5 points or leaves it unchanged, whereas embedding the full Lorentz group costs 2 to 7.5 points in accuracy. 
Only PELICAN and L-GATr-slim surpass the ceiling set by the 53 jet observables by about one point, and exhibit only SO(2) invariance. 

The lifted vector neurons embed the symmetries that are observed to help, but by little: rotations about the beam axis and boosts along it.
The cost of this network is linear in the number of jet constituents $N$ for $p_\mathrm{T}$-sorted inputs, and it uses only operations that an FPGA computes without lookup tables or per-jet divisions.
The advantage of LVNs over DeepSets and JEDI-linear comes from the angular moments that they form: given the same moments, all three networks match in their performance.
The LVN is synthesised on an FPGA and shown to be within one point of JEDI-linear's accuracy while meeting the 100\,ns budget at 16 and 50 constituents. 
On the inputs prescribed by the trigger, it guarantees both symmetries, the boost for massless constituents, at the price of DSPs.

The gap between the LVN and networks such as PELICAN or L-GATr-slim lies at least partly in the latter's non-linear functions of pairs of constituents. 
When a logarithmic pair branch is added to LVNs, this gap is partly recovered.
A pair feature without logarithms, over the few hardest pairs, is the next affordable step.
Furthermore, LUT-aware training may make the LVN even cheaper.
LEAF~\cite{Cox:2026csz} tabulates the constant matrix-vector products of an attention block and leaves the products of two activations in arithmetic.
In the LVN only the invariant path, the scalar MLP, and the head can be tabulated: a learned table is non-linear and would break the equivariance of the channel mixing.
Finally, the benchmark datasets used in this study are appropriate for the presented comparison but do not emulate a realistic trigger case.
A sample with pile-up, Level-1 reconstruction, and trigger rates would show whether a symmetry that does not improve the accuracy here shows robustness there.

\clearpage
\section*{Acknowledgements}

P.O.~and T.K.\AA.~are supported by the Swiss National Science Foundation Grant No. PZ00P2\_201594. 
T.K.\AA.~is supported by the European Research Council (ERC) Starting Grant 2025 LEAP-40, No. 101221106.
This work is supported by the Eric \& Wendy Schmidt Fund for Strategic Innovation through the CERN Next Generation Triggers project (grant agreement SIF-2023-004).

\section*{Code availability}

The code that trains, evaluates and synthesises every model of this paper is available on \texttt{GitHub} at \url{https://github.com/bb511/jet_tagging_gdl}.

\section*{Data availability}

The \texttt{hls4ml} dataset used in the main text and the top-tagging dataset in App.~\ref{app:top} are both~\mbox{public}.
The~\texttt{hls4ml} LHC jet dataset (150 particles)~\cite{Pierini:2020zenodo} is available on Zenodo and on HuggingFace \nolinkurl{fastmachinelearning/hls4ml_lhc_jets_150p}.
The top-tagging reference dataset~\cite{Kasieczka:2019zenodo} is only available on Zenodo.

\clearpage

\bibliographystyle{unsrtnat}
\bibliography{references}

\clearpage
\appendix
\crefalias{section}{appendix}

\section{Full results}
\label{app:results}

Tab.~\ref{tab:clean} completes Tabs.~\ref{tab:embedded} and~\ref{tab:moments} with the AUC and the true-positive rates.
Tab.~\ref{tab:grid_accuracy} gives the accuracy of the five FPGA architectures in every regime, and Tabs.~\ref{tab:probes_cartesian}--\ref{tab:probes_relative} their probe figures; a point of Fig.~\ref{fig:regimes} pairs a regime's accuracy and TV with those of its baseline.
Tab.~\ref{tab:probes_embedded} gives the probe figures of the symmetry-embedded and moment models.
Every number is a mean over the five folds.

Besides the TV of Eq.~\ref{eq:tv}, the probe reports two quantities under each group.
The flip rate is the share of test jets whose predicted class changes under $T$.
A retention compares a working point on the transformed jets with the same point on the clean jets, at the per-class threshold frozen on the clean scores: $\rho_\mathrm{B}$ is the ratio of the rejections at $\varepsilon_\mathrm{S} = 30\,\%$, and $\rho_{1}$ and $\rho_{10}$ are the ratios of the true-positive rates at false-positive rates of 1 and 10\,\%, averaged over the classes.
A working point that no background jet passes counts one jet, a lower bound on its rejection.

\begin{table}[h]
  \centering
  \scriptsize\setlength{\tabcolsep}{2.5pt}
  \begin{tabular}{@{}l *{3}{S[table-format=1.4(2)] S[table-format=2.1(2)] S[table-format=2.1(2)]}@{}}
\toprule
& \multicolumn{3}{c}{$N = 16$} & \multicolumn{3}{c}{$N = 50$} & \multicolumn{3}{c}{$N = 150$} \\
\cmidrule(lr){2-4} \cmidrule(lr){5-7} \cmidrule(lr){8-10}
Model & {AUC} & {TPR$_{1}$ (\%)} & {TPR$_{10}$ (\%)} & {AUC} & {TPR$_{1}$ (\%)} & {TPR$_{10}$ (\%)} & {AUC} & {TPR$_{1}$ (\%)} & {TPR$_{10}$ (\%)} \\
\midrule
LorentzNet & 0.8935(10) & 28.3(3) & 68.5(3) & 0.9468(12) & 49.6(6) & 85.3(3) & 0.9521(7) & 52.5(4) & 86.6(1) \\
PELICAN & 0.9295(2) & 39.9(2) & 79.5(1) & 0.9660(1) & 61.2(3) & 90.3(1) & 0.9703(5) & 64.3(4) & 91.6(1) \\
PELICAN$_\mathrm{Lorentz}$ & 0.8935(8) & 28.3(2) & 68.6(2) & 0.9534(5) & 53.1(4) & 86.9(2) & 0.9511(12) & 51.5(11) & 86.4(3) \\
L-GATr-slim & 0.9266(5) & 38.9(2) & 78.7(2) & 0.9671(3) & 61.8(3) & 90.7(1) & 0.9696(2) & 63.7(3) & 91.4(1) \\
L-GATr-slim$_\mathrm{Lorentz}$ & 0.9064(4) & 31.4(1) & 72.5(1) & 0.9591(5) & 56.3(3) & 88.3(1) & 0.9614(2) & 57.8(2) & 89.1(1) \\
LLoCa$_\mathrm{Lorentz}$ & 0.8866(2) & 26.4(1) & 66.6(1) & 0.9392(24) & 44.1(18) & 83.6(5) & 0.9410(45) & 45.7(24) & 83.9(10) \\
LLoCa$_z$ & 0.9234(3) & 37.5(1) & 77.8(1) & 0.9634(6) & 59.4(4) & 89.4(2) & 0.9664(4) & 61.5(3) & 90.4(1) \\
LLoCa$_{\mathrm{SO}(2)}$ & 0.9216(1) & 36.8(1) & 77.2(1) & 0.9615(7) & 58.4(5) & 88.9(2) & 0.9648(7) & 60.7(4) & 89.9(2) \\
LLoCa$_{\mathrm{SO}(3)}$ & 0.9022(3) & 30.0(1) & 71.3(1) & 0.9563(7) & 54.9(3) & 87.5(2) & 0.9608(4) & 58.0(3) & 88.8(1) \\
\midrule
DeepSets & 0.9160(7) & 34.1(4) & 76.0(2) & 0.9578(5) & 55.7(3) & 88.1(1) & 0.9603(3) & 57.6(2) & 88.8(1) \\
DeepSets + moments & 0.9237(3) & 37.8(1) & 77.9(1) & 0.9624(3) & 59.1(2) & 89.2(1) & 0.9644(0) & 60.4(1) & 89.8(0) \\
JEDI-linear & 0.9216(4) & 36.7(2) & 77.4(1) & 0.9608(3) & 57.7(2) & 88.8(1) & 0.9631(2) & 59.3(1) & 89.5(1) \\
JEDI-linear + moments & 0.9240(3) & 38.0(1) & 77.9(1) & 0.9625(2) & 59.0(1) & 89.2(0) & 0.9644(1) & 60.4(1) & 89.8(0) \\
Moments only MLP & 0.9157(4) & 34.8(1) & 75.2(1) & 0.9572(3) & 55.6(2) & 87.6(1) & 0.9618(2) & 58.8(1) & 89.0(1) \\
Lifted vector neurons & 0.9237(1) & 37.8(1) & 77.8(0) & 0.9626(1) & 59.0(1) & 89.3(0) & 0.9642(2) & 60.2(1) & 89.7(0) \\
\midrule
MLP, 53 observables & {--} & {--} & {--} & {--} & {--} & {--} & 0.9666(1) & 61.9(0) & 90.5(0) \\
MLP, 52 observables & {--} & {--} & {--} & {--} & {--} & {--} & 0.9662(2) & 61.5(2) & 90.3(0) \\
BDT, 53 observables & {--} & {--} & {--} & {--} & {--} & {--} & 0.9665(1) & 61.7(1) & 90.4(0) \\
BDT, 52 observables & {--} & {--} & {--} & {--} & {--} & {--} & 0.9660(0) & 61.4(0) & 90.2(0) \\
\bottomrule
\end{tabular}

  \caption{
  The AUC and the true-positive rates at false-positive rates of 1\,\% (TPR$_{1}$) and 10\,\% (TPR$_{10}$), averaged over the classes, for the models of Tabs.~\ref{tab:embedded} and~\ref{tab:moments} and the jet-level models, which run at $N = 150$ alone.
  The~sample standard deviation over the folds is given in the last digits.
  }
  \label{tab:clean}
\end{table}

\begin{table}[p]
  \centering
  \scriptsize\setlength{\tabcolsep}{2pt}
  \begin{tabular}{@{}l *{9}{S[table-format=2.2(3)]}@{}}
\toprule
& \multicolumn{3}{c}{$[p_x, p_y, p_z, E]$} & \multicolumn{3}{c}{$[p_\mathrm{T}, \eta, \phi]$} & \multicolumn{3}{c}{$[p_\mathrm{T}, \eta_\mathrm{rel}, \phi_\mathrm{rel}]$} \\
\cmidrule(lr){2-4} \cmidrule(lr){5-7} \cmidrule(lr){8-10}
Regime & {$N = 16$} & {50} & {150} & {$N = 16$} & {50} & {150} & {$N = 16$} & {50} & {150} \\
\midrule
\multicolumn{10}{@{}l}{\emph{DeepSets}} \\
\cmidrule{1-10}
Baseline & 57.47(25) & 60.14(45) & 57.85(104) & 60.28(34) & 64.12(21) & 61.51(50) & 70.64(15) & 80.78(9) & 81.50(7) \\
Aug.\ SO(2) & 55.91(345) & 57.43(396) & 57.82(43) & 60.76(32) & 64.72(25) & 62.26(24) & 70.77(9) & 80.77(8) & 81.57(9) \\
Aug.\ SO(1,1) & 54.51(313) & 60.04(82) & 57.80(129) & 60.05(30) & 64.14(30) & 60.42(39) & 70.78(3) & 80.85(15) & 81.80(7) \\
Aug.\ SO(3) & 42.29(663) & 49.45(83) & 45.84(8) & 56.68(32) & 61.44(27) & 57.71(44) & 65.62(16) & 78.21(24) & 79.36(15) \\
SCL SO(2) & 57.93(18) & 58.81(304) & 56.08(366) & 60.25(23) & 64.03(39) & 60.88(26) & 70.77(11) & 80.96(2) & 81.42(9) \\
SCL SO(1,1) & 56.99(61) & 60.26(72) & 58.29(291) & 60.58(20) & 64.32(42) & 62.43(13) & 70.75(15) & 80.86(5) & 81.47(9) \\
SCL SO(3) & 53.94(429) & 58.78(55) & 52.29(157) & 60.38(19) & 65.05(35) & 61.77(56) & 70.96(7) & 80.97(4) & 81.72(8) \\
\midrule
\multicolumn{10}{@{}l}{\emph{MLP}} \\
\cmidrule{1-10}
Baseline & 54.42(42) & 59.37(29) & 60.13(26) & 66.02(14) & 68.04(27) & 67.63(26) & 69.69(16) & 77.90(4) & 77.39(25) \\
Aug.\ SO(2) & 55.55(52) & 60.11(13) & 60.91(18) & 66.51(14) & 69.61(22) & 69.96(40) & 69.74(8) & 77.99(12) & 77.11(7) \\
Aug.\ SO(1,1) & 55.22(28) & 59.92(26) & 57.40(22) & 65.77(17) & 68.04(35) & 67.73(41) & 69.68(14) & 77.93(9) & 77.92(58) \\
Aug.\ SO(3) & 52.69(18) & 57.10(24) & 56.97(28) & 62.12(19) & 66.28(19) & 65.80(34) & 66.07(5) & 77.37(4) & 77.46(6) \\
SCL SO(2) & 55.47(35) & 60.11(35) & 60.54(34) & 65.47(13) & 68.28(21) & 67.66(36) & 69.63(4) & 77.89(7) & 77.24(11) \\
SCL SO(1,1) & 54.68(30) & 60.32(18) & 59.26(86) & 65.64(7) & 68.46(19) & 67.44(39) & 69.71(9) & 77.97(9) & 77.65(5) \\
SCL SO(3) & 53.32(34) & 58.30(20) & 55.35(39) & 65.60(11) & 68.19(41) & 66.48(51) & 69.63(10) & 78.36(11) & 77.62(10) \\
\midrule
\multicolumn{10}{@{}l}{\emph{JetFormer}} \\
\cmidrule{1-10}
Baseline & 66.64(64) & 65.07(603) & 70.1(131) & 71.21(7) & 81.76(13) & 81.73(19) & 71.60(4) & 82.05(10) & 82.45(5) \\
Aug.\ SO(2) & 55.10(29) & 62.3(124) & 68.81(811) & 71.54(7) & 80.59(265) & 82.76(13) & 71.75(10) & 81.93(4) & 82.58(6) \\
Aug.\ SO(1,1) & 54.52(8) & 50.67(7) & 59.1(102) & 71.38(1) & 81.71(16) & 82.16(9) & 71.75(9) & 81.99(9) & 82.35(6) \\
Aug.\ SO(3) & 36.07(5) & 45.94(384) & 44.87(101) & 67.84(9) & 80.17(15) & 80.99(23) & 67.85(25) & 80.81(2) & 81.77(4) \\
SCL SO(2) & 59.72(708) & 62.35(13) & 64.21(859) & 71.37(12) & 82.05(13) & 82.42(6) & 71.60(6) & 82.08(4) & 82.50(12) \\
SCL SO(1,1) & 54.36(13) & 62.79(12) & 63.42(34) & 71.22(12) & 81.57(7) & 81.55(54) & 71.72(5) & 82.15(8) & 82.64(9) \\
SCL SO(3) & 64.65(462) & 50.45(23) & 53.7(133) & 71.27(7) & 81.68(6) & 81.88(9) & 71.54(13) & 82.01(9) & 82.89(5) \\
\midrule
\multicolumn{10}{@{}l}{\emph{Linformer}} \\
\cmidrule{1-10}
Baseline & 66.40(46) & 71.05(258) & 71.50(488) & 69.74(34) & 79.01(66) & 77.25(50) & 71.76(11) & 81.38(20) & 82.06(17) \\
Aug.\ SO(2) & 66.91(62) & 69.60(168) & 69.96(353) & 69.75(78) & 73.49(646) & 78.71(70) & 71.64(10) & 81.24(10) & 81.91(23) \\
Aug.\ SO(1,1) & 67.87(197) & 72.40(236) & 71.03(75) & 64.12(408) & 77.30(155) & 78.36(109) & 71.72(13) & 81.47(10) & 81.87(19) \\
Aug.\ SO(3) & 62.48(109) & 69.45(30) & 71.06(266) & 65.21(11) & 75.94(26) & 61.1(192) & 67.30(9) & 79.05(9) & 79.49(63) \\
SCL SO(2) & 68.35(123) & 72.00(205) & 76.89(86) & 70.11(7) & 77.33(22) & 75.62(70) & 71.79(13) & 81.94(25) & 82.23(4) \\
SCL SO(1,1) & 66.14(120) & 71.24(28) & 72.00(371) & 69.60(10) & 75.94(106) & 76.46(34) & 71.79(8) & 81.84(10) & 82.12(16) \\
SCL SO(3) & 64.31(16) & 71.69(349) & 69.12(132) & 69.23(13) & 74.99(139) & 74.95(111) & 71.65(9) & 81.22(12) & 82.03(11) \\
\midrule
\multicolumn{10}{@{}l}{\emph{JEDI-linear}} \\
\cmidrule{1-10}
Baseline & 57.80(74) & 61.80(276) & 61.17(258) & 62.75(42) & 66.35(20) & 64.89(21) & 71.61(10) & 81.45(8) & 82.05(6) \\
Aug.\ SO(2) & 59.69(239) & 60.49(308) & 57.82(246) & 63.00(15) & 66.23(24) & 64.41(36) & 71.54(3) & 81.32(8) & 82.04(6) \\
Aug.\ SO(1,1) & 60.39(27) & 52.25(142) & 56.07(228) & 62.22(37) & 66.20(61) & 64.63(41) & 71.52(6) & 81.39(5) & 82.01(6) \\
Aug.\ SO(3) & 50.64(268) & 44.42(4) & 53.90(129) & 58.80(23) & 62.26(45) & 62.48(40) & 66.79(3) & 78.92(13) & 79.50(6) \\
SCL SO(2) & 57.42(265) & 57.18(301) & 61.43(61) & 62.57(10) & 66.17(26) & 64.69(46) & 71.54(6) & 81.38(6) & 81.96(6) \\
SCL SO(1,1) & 59.28(229) & 59.44(305) & 56.89(182) & 62.72(28) & 65.90(49) & 64.18(67) & 71.51(8) & 81.37(9) & 82.08(7) \\
SCL SO(3) & 60.33(48) & 60.84(255) & 61.05(262) & 62.68(29) & 66.42(48) & 64.28(39) & 71.50(6) & 81.56(9) & 82.20(4) \\
\bottomrule
\end{tabular}

  \caption{
  Accuracy (\%) of the five FPGA architectures in each regime and input representation, with the sample standard deviation over the folds in the last digits.
  Aug.: data augmentation; SCL: symmetry-consistency loss.
  }
  \label{tab:grid_accuracy}
\end{table}

\begin{table}[p]
  \centering
  \scriptsize\setlength{\tabcolsep}{2pt}
  \begin{tabular}{@{}ll *{15}{r}@{}}
\toprule
& & \multicolumn{5}{c}{$N = 16$} & \multicolumn{5}{c}{$N = 50$} & \multicolumn{5}{c}{$N = 150$} \\
\cmidrule(lr){3-7} \cmidrule(lr){8-12} \cmidrule(lr){13-17}
Group & Regime & {TV} & {Flip} & {$\rho_\mathrm{B}$} & {$\rho_{1}$} & {$\rho_{10}$} & {TV} & {Flip} & {$\rho_\mathrm{B}$} & {$\rho_{1}$} & {$\rho_{10}$} & {TV} & {Flip} & {$\rho_\mathrm{B}$} & {$\rho_{1}$} & {$\rho_{10}$} \\
\midrule
\multicolumn{17}{@{}l}{\emph{DeepSets}} \\
\cmidrule{1-17}
SO(2) & Base & 106 & 19.4 & 1.00 & 1.00 & 1.00 & 135 & 22.2 & 1.00 & 1.00 & 1.00 & 130 & 22.9 & 1.00 & 1.00 & 1.00 \\
 & Aug. & 90.1 & 16.7 & 1.00 & 1.00 & 1.00 & 97.0 & 16.6 & 1.00 & 1.00 & 1.00 & 129 & 22.6 & 1.00 & 1.00 & 1.00 \\
 & SCL & 102 & 18.6 & 1.00 & 1.00 & 1.00 & 96.8 & 16.4 & 1.00 & 1.00 & 1.00 & 109 & 18.5 & 1.00 & 1.00 & 1.00 \\
SO(1,1) & Base & 121 & 21.3 & 1.00 & 0.94 & 0.97 & 138 & 22.0 & 1.00 & 0.95 & 0.97 & 133 & 22.8 & 0.98 & 0.96 & 0.97 \\
 & Aug. & 93.5 & 18.0 & 1.00 & 1.02 & 1.00 & 116 & 19.2 & 1.00 & 0.98 & 1.00 & 125 & 21.3 & 1.00 & 0.98 & 0.99 \\
 & SCL & 107 & 19.6 & 1.00 & 0.97 & 0.98 & 129 & 20.8 & 0.99 & 0.96 & 0.97 & 79.3 & 13.9 & 1.00 & 0.97 & 0.98 \\
SO(3) & Base & 301 & 43.9 & 0.95 & 0.85 & 0.79 & 258 & 38.0 & 0.79 & 0.85 & 0.85 & 231 & 36.7 & 0.86 & 0.90 & 0.88 \\
 & Aug. & 112 & 23.2 & 1.00 & 1.00 & 0.99 & 186 & 37.0 & 0.99 & 1.00 & 1.00 & 3.91 & 0.85 & 1.00 & 1.00 & 1.00 \\
 & SCL & 295 & 45.9 & 0.98 & 0.83 & 0.79 & 231 & 36.9 & 0.83 & 0.86 & 0.87 & 292 & 47.2 & 1.15 & 0.63 & 0.69 \\
\midrule
\multicolumn{17}{@{}l}{\emph{MLP}} \\
\cmidrule{1-17}
SO(2) & Base & 148 & 25.0 & 1.00 & 0.99 & 1.00 & 150 & 23.4 & 1.00 & 1.01 & 1.00 & 131 & 21.1 & 1.00 & 1.00 & 1.00 \\
 & Aug. & 114 & 19.9 & 1.00 & 1.00 & 1.00 & 108 & 18.5 & 1.00 & 1.00 & 1.00 & 107 & 17.6 & 1.00 & 1.00 & 1.00 \\
 & SCL & 138 & 23.1 & 1.00 & 1.00 & 1.00 & 119 & 19.3 & 1.00 & 1.00 & 1.00 & 113 & 18.8 & 0.99 & 1.00 & 1.00 \\
SO(1,1) & Base & 115 & 19.4 & 0.96 & 0.99 & 0.97 & 110 & 17.0 & 0.97 & 1.00 & 0.98 & 93.6 & 15.1 & 0.98 & 0.99 & 0.98 \\
 & Aug. & 74.7 & 13.6 & 1.01 & 0.97 & 0.98 & 62.6 & 10.6 & 1.00 & 0.99 & 0.99 & 68.8 & 12.1 & 1.01 & 0.98 & 0.99 \\
 & SCL & 107 & 18.4 & 0.96 & 0.99 & 0.98 & 72.0 & 12.0 & 0.99 & 1.00 & 0.99 & 64.5 & 11.1 & 0.99 & 1.00 & 0.99 \\
SO(3) & Base & 410 & 54.6 & 1.23 & 0.70 & 0.70 & 412 & 50.9 & 1.09 & 0.65 & 0.70 & 398 & 50.4 & 1.23 & 0.58 & 0.69 \\
 & Aug. & 156 & 29.4 & 1.00 & 1.00 & 1.00 & 162 & 27.4 & 0.99 & 1.00 & 1.00 & 147 & 25.8 & 1.00 & 1.01 & 1.00 \\
 & SCL & 322 & 48.8 & 1.01 & 0.91 & 0.80 & 271 & 39.7 & 1.10 & 0.79 & 0.82 & 262 & 43.0 & 1.22 & 0.62 & 0.73 \\
\midrule
\multicolumn{17}{@{}l}{\emph{JetFormer}} \\
\cmidrule{1-17}
SO(2) & Base & 109 & 13.3 & 1.00 & 1.00 & 1.00 & 92.7 & 13.1 & 1.01 & 1.00 & 1.00 & 85.0 & 10.6 & 1.02 & 1.00 & 1.00 \\
 & Aug. & 45.0 & 7.1 & 1.00 & 1.00 & 1.00 & 41.7 & 7.3 & 1.00 & 1.00 & 1.00 & 51.7 & 6.1 & 1.00 & 1.00 & 1.00 \\
 & SCL & 132 & 20.1 & 1.00 & 1.00 & 1.00 & 67.7 & 9.2 & 1.00 & 1.00 & 1.00 & 70.2 & 9.8 & 1.00 & 1.00 & 1.00 \\
SO(1,1) & Base & 145 & 17.4 & 0.90 & 1.02 & 0.99 & 80.5 & 10.4 & 0.97 & 1.01 & 0.99 & 91.2 & 11.7 & 0.97 & 1.00 & 0.99 \\
 & Aug. & 14.6 & 2.5 & 1.00 & 1.02 & 1.00 & 34.9 & 7.2 & 1.01 & 0.98 & 0.99 & 38.5 & 6.0 & 1.01 & 1.00 & 0.99 \\
 & SCL & 0.05 & 0.01 & 1.00 & 1.00 & 1.00 & 0.05 & 0.01 & 1.00 & 1.00 & 1.00 & 0.04 & 0.01 & 1.00 & 1.00 & 1.00 \\
SO(3) & Base & 402 & 47.3 & 1.06 & 0.60 & 0.73 & 411 & 48.9 & 1.13 & 0.56 & 0.72 & 366 & 42.6 & 1.41 & 0.55 & 0.75 \\
 & Aug. & 3.33 & 1.2 & 1.00 & 1.00 & 1.00 & 35.7 & 6.3 & 1.00 & 1.00 & 1.00 & 6.42 & 1.7 & 1.00 & 1.00 & 1.00 \\
 & SCL & 302 & 39.3 & 1.29 & 0.60 & 0.80 & 245 & 40.0 & 1.01 & 0.67 & 0.75 & 276 & 45.6 & 1.23 & 0.72 & 0.77 \\
\midrule
\multicolumn{17}{@{}l}{\emph{Linformer}} \\
\cmidrule{1-17}
SO(2) & Base & 113 & 14.2 & 1.00 & 1.00 & 1.00 & 142 & 16.3 & 1.00 & 1.00 & 1.00 & 120 & 13.8 & 1.00 & 1.00 & 1.00 \\
 & Aug. & 103 & 12.9 & 1.00 & 1.00 & 1.00 & 134 & 15.9 & 1.00 & 1.00 & 1.00 & 129 & 14.8 & 1.00 & 1.00 & 1.00 \\
 & SCL & 74.0 & 9.5 & 1.01 & 1.00 & 1.00 & 121 & 13.9 & 1.00 & 1.00 & 1.00 & 54.4 & 5.9 & 0.99 & 1.00 & 1.00 \\
SO(1,1) & Base & 97.4 & 12.3 & 0.93 & 0.99 & 0.98 & 103 & 11.7 & 0.97 & 0.98 & 0.99 & 93.7 & 10.8 & 0.97 & 0.98 & 0.99 \\
 & Aug. & 58.1 & 7.2 & 0.99 & 0.99 & 1.00 & 72.2 & 8.2 & 0.99 & 1.00 & 1.00 & 76.4 & 8.6 & 1.02 & 0.99 & 1.00 \\
 & SCL & 83.1 & 10.6 & 0.99 & 0.98 & 0.99 & 79.6 & 9.5 & 0.99 & 0.99 & 0.99 & 87.4 & 9.5 & 0.98 & 1.00 & 0.99 \\
SO(3) & Base & 377 & 45.8 & 1.14 & 0.61 & 0.74 & 398 & 45.4 & 1.23 & 0.53 & 0.74 & 395 & 45.3 & 1.27 & 0.52 & 0.73 \\
 & Aug. & 107 & 15.2 & 1.00 & 1.00 & 1.00 & 138 & 16.5 & 1.01 & 0.99 & 1.00 & 126 & 14.7 & 1.00 & 1.00 & 1.00 \\
 & SCL & 242 & 31.8 & 1.03 & 0.75 & 0.86 & 97.6 & 13.2 & 0.98 & 0.94 & 0.98 & 213 & 27.0 & 1.11 & 0.73 & 0.91 \\
\midrule
\multicolumn{17}{@{}l}{\emph{JEDI-linear}} \\
\cmidrule{1-17}
SO(2) & Base & 113 & 20.3 & 1.00 & 1.00 & 1.00 & 118 & 18.3 & 1.00 & 1.00 & 1.00 & 115 & 18.3 & 1.00 & 1.00 & 1.00 \\
 & Aug. & 91.8 & 15.8 & 1.00 & 1.00 & 1.00 & 118 & 19.6 & 1.00 & 1.00 & 1.00 & 79.9 & 13.9 & 1.00 & 1.00 & 1.00 \\
 & SCL & 101 & 18.6 & 1.00 & 1.00 & 1.00 & 104 & 17.8 & 1.00 & 1.00 & 1.00 & 109 & 17.5 & 1.00 & 1.00 & 1.00 \\
SO(1,1) & Base & 122 & 21.0 & 0.99 & 0.97 & 0.98 & 129 & 19.1 & 0.94 & 0.98 & 0.98 & 120 & 18.8 & 0.95 & 0.98 & 0.98 \\
 & Aug. & 83.0 & 13.7 & 0.99 & 0.99 & 1.00 & 16.0 & 3.6 & 1.01 & 0.99 & 0.99 & 39.8 & 7.4 & 1.00 & 1.00 & 1.00 \\
 & SCL & 69.1 & 12.6 & 1.00 & 0.98 & 0.99 & 99.7 & 16.5 & 0.98 & 0.98 & 0.98 & 131 & 22.0 & 0.97 & 0.98 & 0.97 \\
SO(3) & Base & 292 & 42.9 & 1.00 & 0.82 & 0.79 & 268 & 37.3 & 0.71 & 0.83 & 0.84 & 258 & 37.0 & 0.78 & 0.87 & 0.86 \\
 & Aug. & 160 & 32.6 & 0.99 & 1.00 & 1.00 & 5.47 & 1.2 & 1.00 & 1.00 & 1.00 & 180 & 32.4 & 0.99 & 1.02 & 1.00 \\
 & SCL & 238 & 37.2 & 0.97 & 0.75 & 0.81 & 235 & 35.5 & 0.77 & 0.83 & 0.86 & 243 & 35.4 & 0.81 & 0.86 & 0.86 \\
\bottomrule
\end{tabular}

  \caption{
  Probe figures of the five FPGA architectures on $[p_x, p_y, p_z, E]$.
  Each row is measured under the group in its first column, for the baseline (Base) and for the augmentation (Aug.) and the SCL that trained on that group.
  TV in units of $10^{-3}$, flip rate in per cent.
  }
  \label{tab:probes_cartesian}
\end{table}

\begin{table}[p]
  \centering
  \scriptsize\setlength{\tabcolsep}{2pt}
  \begin{tabular}{@{}ll *{15}{r}@{}}
\toprule
& & \multicolumn{5}{c}{$N = 16$} & \multicolumn{5}{c}{$N = 50$} & \multicolumn{5}{c}{$N = 150$} \\
\cmidrule(lr){3-7} \cmidrule(lr){8-12} \cmidrule(lr){13-17}
Group & Regime & {TV} & {Flip} & {$\rho_\mathrm{B}$} & {$\rho_{1}$} & {$\rho_{10}$} & {TV} & {Flip} & {$\rho_\mathrm{B}$} & {$\rho_{1}$} & {$\rho_{10}$} & {TV} & {Flip} & {$\rho_\mathrm{B}$} & {$\rho_{1}$} & {$\rho_{10}$} \\
\midrule
\multicolumn{17}{@{}l}{\emph{DeepSets}} \\
\cmidrule{1-17}
SO(2) & Base & 74.7 & 13.3 & 1.01 & 1.00 & 1.00 & 76.5 & 12.4 & 1.00 & 1.00 & 1.00 & 76.8 & 13.2 & 1.00 & 1.00 & 1.00 \\
 & Aug. & 64.8 & 11.5 & 1.00 & 1.00 & 1.00 & 70.5 & 11.2 & 1.00 & 1.00 & 1.00 & 79.1 & 13.0 & 1.00 & 1.00 & 1.00 \\
 & SCL & 55.1 & 10.2 & 1.00 & 1.00 & 1.00 & 71.7 & 11.6 & 1.00 & 1.00 & 1.00 & 70.8 & 12.0 & 1.00 & 1.00 & 1.00 \\
SO(1,1) & Base & 76.1 & 12.9 & 0.96 & 0.99 & 0.98 & 69.4 & 10.6 & 0.99 & 0.97 & 0.98 & 79.8 & 13.0 & 0.96 & 0.98 & 0.98 \\
 & Aug. & 29.8 & 5.8 & 1.00 & 0.98 & 0.99 & 49.8 & 8.0 & 1.00 & 0.99 & 0.99 & 42.8 & 7.1 & 1.01 & 0.98 & 0.99 \\
 & SCL & 34.1 & 5.9 & 1.00 & 0.97 & 0.98 & 75.6 & 11.2 & 0.99 & 0.97 & 0.98 & 65.0 & 10.6 & 0.98 & 0.97 & 0.98 \\
SO(3) & Base & 283 & 41.7 & 0.79 & 0.83 & 0.77 & 247 & 33.9 & 0.63 & 0.89 & 0.81 & 242 & 35.8 & 0.59 & 0.96 & 0.83 \\
 & Aug. & 87.1 & 16.8 & 1.05 & 0.92 & 0.95 & 97.0 & 16.2 & 0.97 & 0.99 & 0.98 & 119 & 20.1 & 1.00 & 0.95 & 0.98 \\
 & SCL & 156 & 29.6 & 0.86 & 0.85 & 0.85 & 187 & 28.7 & 0.70 & 0.90 & 0.85 & 159 & 27.4 & 0.79 & 0.98 & 0.87 \\
\midrule
\multicolumn{17}{@{}l}{\emph{MLP}} \\
\cmidrule{1-17}
SO(2) & Base & 75.1 & 9.1 & 1.00 & 1.00 & 1.00 & 135 & 17.0 & 0.99 & 1.00 & 1.00 & 135 & 16.9 & 1.00 & 1.00 & 1.00 \\
 & Aug. & 72.7 & 9.1 & 1.00 & 1.00 & 1.00 & 103 & 13.3 & 1.00 & 1.00 & 1.00 & 99.8 & 13.2 & 1.00 & 1.00 & 1.00 \\
 & SCL & 104 & 12.7 & 1.00 & 1.00 & 1.00 & 146 & 17.7 & 1.00 & 1.00 & 1.00 & 130 & 16.6 & 1.00 & 1.00 & 1.00 \\
SO(1,1) & Base & 57.6 & 7.2 & 0.96 & 0.99 & 0.99 & 61.1 & 7.6 & 0.99 & 0.98 & 0.99 & 68.0 & 8.5 & 1.00 & 0.98 & 0.99 \\
 & Aug. & 28.3 & 3.7 & 1.00 & 0.99 & 1.00 & 37.1 & 4.7 & 1.00 & 0.99 & 1.00 & 39.5 & 5.1 & 1.00 & 0.98 & 1.00 \\
 & SCL & 41.9 & 5.4 & 0.98 & 0.99 & 0.99 & 50.6 & 6.3 & 0.99 & 0.98 & 0.99 & 35.3 & 5.2 & 1.00 & 0.99 & 0.99 \\
SO(3) & Base & 389 & 47.5 & 0.96 & 0.63 & 0.72 & 401 & 47.3 & 1.04 & 0.56 & 0.73 & 401 & 47.4 & 1.09 & 0.56 & 0.72 \\
 & Aug. & 112 & 16.5 & 1.05 & 0.91 & 0.98 & 151 & 21.6 & 1.02 & 0.95 & 0.98 & 150 & 22.1 & 1.04 & 0.95 & 0.99 \\
 & SCL & 284 & 38.5 & 1.20 & 0.59 & 0.80 & 223 & 31.5 & 1.12 & 0.65 & 0.90 & 346 & 44.3 & 1.13 & 0.53 & 0.76 \\
\midrule
\multicolumn{17}{@{}l}{\emph{JetFormer}} \\
\cmidrule{1-17}
SO(2) & Base & 44.8 & 4.9 & 1.00 & 1.00 & 1.00 & 40.6 & 3.7 & 1.01 & 1.00 & 1.00 & 66.0 & 6.1 & 1.00 & 1.00 & 1.00 \\
 & Aug. & 28.3 & 3.0 & 1.00 & 1.00 & 1.00 & 42.7 & 4.2 & 0.99 & 1.00 & 1.00 & 37.0 & 3.3 & 1.00 & 1.00 & 1.00 \\
 & SCL & 36.3 & 4.1 & 1.00 & 1.00 & 1.00 & 17.4 & 1.7 & 0.99 & 1.00 & 1.00 & 37.3 & 3.5 & 1.01 & 1.00 & 1.00 \\
SO(1,1) & Base & 51.1 & 5.8 & 0.91 & 1.01 & 0.99 & 37.4 & 3.5 & 0.94 & 1.01 & 1.00 & 42.4 & 4.0 & 0.95 & 1.01 & 1.00 \\
 & Aug. & 17.0 & 1.9 & 0.99 & 1.00 & 1.00 & 15.0 & 1.3 & 0.98 & 1.01 & 1.00 & 17.8 & 1.6 & 0.98 & 1.01 & 1.00 \\
 & SCL & 38.4 & 4.6 & 0.95 & 1.01 & 0.99 & 33.3 & 3.2 & 0.97 & 1.01 & 1.00 & 38.1 & 3.6 & 0.97 & 1.01 & 1.00 \\
SO(3) & Base & 380 & 43.1 & 0.85 & 0.62 & 0.74 & 344 & 35.5 & 0.77 & 0.61 & 0.79 & 331 & 33.7 & 0.91 & 0.61 & 0.81 \\
 & Aug. & 49.8 & 5.9 & 0.99 & 0.99 & 1.00 & 53.4 & 5.0 & 1.03 & 0.99 & 1.00 & 49.2 & 4.5 & 1.00 & 0.99 & 1.00 \\
 & SCL & 321 & 37.5 & 1.07 & 0.65 & 0.80 & 187 & 19.1 & 0.74 & 0.83 & 0.94 & 238 & 24.0 & 0.96 & 0.73 & 0.92 \\
\midrule
\multicolumn{17}{@{}l}{\emph{Linformer}} \\
\cmidrule{1-17}
SO(2) & Base & 70.4 & 8.1 & 1.00 & 1.00 & 1.00 & 70.7 & 6.5 & 0.99 & 1.00 & 1.00 & 75.0 & 7.7 & 1.00 & 1.00 & 1.00 \\
 & Aug. & 56.5 & 6.6 & 1.00 & 1.00 & 1.00 & 59.8 & 6.4 & 1.00 & 1.00 & 1.00 & 75.2 & 7.1 & 0.99 & 1.00 & 1.00 \\
 & SCL & 39.7 & 4.8 & 1.00 & 1.00 & 1.00 & 52.2 & 5.6 & 1.00 & 1.00 & 1.00 & 28.8 & 3.3 & 1.01 & 1.00 & 1.00 \\
SO(1,1) & Base & 49.2 & 5.9 & 0.96 & 1.00 & 0.99 & 36.0 & 3.4 & 0.99 & 1.00 & 1.00 & 42.6 & 4.3 & 0.98 & 1.01 & 1.00 \\
 & Aug. & 25.5 & 3.4 & 1.00 & 1.00 & 1.00 & 24.3 & 2.5 & 0.98 & 1.00 & 1.00 & 28.7 & 2.7 & 1.02 & 1.00 & 1.00 \\
 & SCL & 23.7 & 3.0 & 0.99 & 1.00 & 1.00 & 22.5 & 2.3 & 0.99 & 1.00 & 1.00 & 28.5 & 3.0 & 0.99 & 1.00 & 1.00 \\
SO(3) & Base & 378 & 44.2 & 0.83 & 0.62 & 0.74 & 374 & 39.7 & 0.86 & 0.58 & 0.77 & 352 & 37.6 & 0.88 & 0.58 & 0.79 \\
 & Aug. & 88.1 & 11.3 & 1.02 & 0.95 & 0.99 & 119 & 11.5 & 1.06 & 0.95 & 0.99 & 117 & 17.0 & 1.06 & 0.94 & 0.98 \\
 & SCL & 226 & 29.8 & 1.03 & 0.68 & 0.86 & 217 & 23.8 & 1.06 & 0.75 & 0.92 & 168 & 18.6 & 0.93 & 0.84 & 0.96 \\
\midrule
\multicolumn{17}{@{}l}{\emph{JEDI-linear}} \\
\cmidrule{1-17}
SO(2) & Base & 69.5 & 10.0 & 1.00 & 1.00 & 1.00 & 79.9 & 11.4 & 1.00 & 1.00 & 1.00 & 85.7 & 12.4 & 1.00 & 1.00 & 1.00 \\
 & Aug. & 61.4 & 9.2 & 1.00 & 1.00 & 1.00 & 76.9 & 11.1 & 1.00 & 1.00 & 1.00 & 77.6 & 11.2 & 1.00 & 1.00 & 1.00 \\
 & SCL & 44.3 & 7.0 & 1.00 & 1.00 & 1.00 & 53.8 & 7.9 & 1.00 & 1.00 & 1.00 & 56.8 & 8.4 & 0.99 & 1.00 & 1.00 \\
SO(1,1) & Base & 64.2 & 9.1 & 0.95 & 1.01 & 0.99 & 60.4 & 8.0 & 0.98 & 0.99 & 0.99 & 67.7 & 9.4 & 0.97 & 0.98 & 0.99 \\
 & Aug. & 39.7 & 6.2 & 1.00 & 1.00 & 1.00 & 41.7 & 5.8 & 0.99 & 1.00 & 1.00 & 34.9 & 5.0 & 1.00 & 0.99 & 1.00 \\
 & SCL & 57.5 & 8.2 & 0.96 & 1.00 & 0.99 & 47.5 & 6.5 & 0.98 & 0.99 & 0.99 & 62.7 & 8.9 & 0.97 & 0.98 & 0.99 \\
SO(3) & Base & 306 & 41.5 & 0.77 & 0.75 & 0.76 & 274 & 35.3 & 0.62 & 0.80 & 0.80 & 287 & 37.8 & 0.59 & 0.86 & 0.80 \\
 & Aug. & 95.1 & 15.7 & 1.00 & 0.95 & 0.98 & 99.0 & 15.4 & 1.00 & 0.96 & 0.98 & 122 & 18.9 & 0.99 & 0.98 & 0.98 \\
 & SCL & 218 & 33.3 & 0.85 & 0.75 & 0.83 & 199 & 29.0 & 0.70 & 0.86 & 0.86 & 233 & 33.0 & 0.77 & 0.81 & 0.83 \\
\bottomrule
\end{tabular}

  \caption{
  As Tab.~\ref{tab:probes_cartesian}, on $[p_\mathrm{T}, \eta, \phi]$.
  }
  \label{tab:probes_cylindrical}
\end{table}

\begin{table}[p]
  \centering
  \scriptsize\setlength{\tabcolsep}{2pt}
  \begin{tabular}{@{}ll *{15}{r}@{}}
\toprule
& & \multicolumn{5}{c}{$N = 16$} & \multicolumn{5}{c}{$N = 50$} & \multicolumn{5}{c}{$N = 150$} \\
\cmidrule(lr){3-7} \cmidrule(lr){8-12} \cmidrule(lr){13-17}
Group & Regime & {TV} & {Flip} & {$\rho_\mathrm{B}$} & {$\rho_{1}$} & {$\rho_{10}$} & {TV} & {Flip} & {$\rho_\mathrm{B}$} & {$\rho_{1}$} & {$\rho_{10}$} & {TV} & {Flip} & {$\rho_\mathrm{B}$} & {$\rho_{1}$} & {$\rho_{10}$} \\
\midrule
\multicolumn{17}{@{}l}{\emph{DeepSets}} \\
\cmidrule{1-17}
SO(2) & Base & 0.00 & 0.00 & 1.00 & 1.00 & 1.00 & 0.00 & 0.00 & 1.00 & 1.00 & 1.00 & 0.00 & 0.00 & 1.00 & 1.00 & 1.00 \\
 & Aug. & 0.00 & 0.00 & 1.00 & 1.00 & 1.00 & 0.00 & 0.00 & 1.00 & 1.00 & 1.00 & 0.00 & 0.00 & 1.00 & 1.00 & 1.00 \\
 & SCL & 0.00 & 0.00 & 1.00 & 1.00 & 1.00 & 0.00 & 0.00 & 1.00 & 1.00 & 1.00 & 0.00 & 0.00 & 1.00 & 1.00 & 1.00 \\
SO(1,1) & Base & 4.23 & 0.40 & 1.00 & 1.00 & 1.00 & 4.38 & 0.38 & 1.00 & 1.00 & 1.00 & 5.08 & 0.44 & 1.00 & 1.00 & 1.00 \\
 & Aug. & 4.21 & 0.41 & 1.00 & 1.00 & 1.00 & 4.54 & 0.40 & 1.00 & 1.00 & 1.00 & 4.86 & 0.43 & 1.00 & 1.00 & 1.00 \\
 & SCL & 3.47 & 0.34 & 1.00 & 1.00 & 1.00 & 4.46 & 0.39 & 1.00 & 1.00 & 1.00 & 4.08 & 0.35 & 0.99 & 1.00 & 1.00 \\
SO(3) & Base & 362 & 41.5 & 0.77 & 0.65 & 0.74 & 340 & 35.6 & 0.87 & 0.62 & 0.77 & 335 & 35.1 & 0.72 & 0.63 & 0.77 \\
 & Aug. & 83.4 & 9.9 & 1.01 & 0.94 & 0.98 & 83.1 & 7.5 & 1.12 & 0.96 & 0.99 & 79.8 & 7.1 & 1.07 & 0.98 & 0.99 \\
 & SCL & 317 & 37.9 & 0.98 & 0.63 & 0.78 & 295 & 31.1 & 1.02 & 0.64 & 0.85 & 256 & 26.3 & 1.12 & 0.65 & 0.89 \\
\midrule
\multicolumn{17}{@{}l}{\emph{MLP}} \\
\cmidrule{1-17}
SO(2) & Base & 0.00 & 0.00 & 1.00 & 1.00 & 1.00 & 0.00 & 0.00 & 1.00 & 1.00 & 1.00 & 0.00 & 0.00 & 1.00 & 1.00 & 1.00 \\
 & Aug. & 0.00 & 0.00 & 1.00 & 1.00 & 1.00 & 0.00 & 0.00 & 1.00 & 1.00 & 1.00 & 0.00 & 0.00 & 1.00 & 1.00 & 1.00 \\
 & SCL & 0.00 & 0.00 & 1.00 & 1.00 & 1.00 & 0.00 & 0.00 & 1.00 & 1.00 & 1.00 & 0.00 & 0.00 & 1.00 & 1.00 & 1.00 \\
SO(1,1) & Base & 4.43 & 0.46 & 1.00 & 1.00 & 1.00 & 7.72 & 0.73 & 1.00 & 1.00 & 1.00 & 10.0 & 0.96 & 1.00 & 1.00 & 1.00 \\
 & Aug. & 4.08 & 0.42 & 1.00 & 1.00 & 1.00 & 7.18 & 0.67 & 1.00 & 1.00 & 1.00 & 7.93 & 0.76 & 1.00 & 1.00 & 1.00 \\
 & SCL & 4.47 & 0.45 & 1.00 & 1.00 & 1.00 & 1.29 & 0.13 & 1.00 & 1.00 & 1.00 & 1.17 & 0.13 & 1.00 & 1.00 & 1.00 \\
SO(3) & Base & 381 & 43.6 & 0.81 & 0.64 & 0.74 & 376 & 39.5 & 0.62 & 0.60 & 0.76 & 369 & 38.7 & 0.65 & 0.61 & 0.77 \\
 & Aug. & 89.4 & 10.9 & 0.99 & 0.93 & 0.97 & 105 & 9.9 & 1.04 & 0.96 & 0.99 & 107 & 10.0 & 1.10 & 0.96 & 0.99 \\
 & SCL & 283 & 34.4 & 0.97 & 0.65 & 0.82 & 175 & 18.5 & 0.83 & 0.82 & 0.95 & 151 & 16.4 & 0.90 & 0.85 & 0.96 \\
\midrule
\multicolumn{17}{@{}l}{\emph{JetFormer}} \\
\cmidrule{1-17}
SO(2) & Base & 0.00 & 0.00 & 1.00 & 1.00 & 1.00 & 0.00 & 0.00 & 1.00 & 1.00 & 1.00 & 0.00 & 0.00 & 1.00 & 1.00 & 1.00 \\
 & Aug. & 0.00 & 0.00 & 1.00 & 1.00 & 1.00 & 0.00 & 0.00 & 1.00 & 1.00 & 1.00 & 0.00 & 0.00 & 1.00 & 1.00 & 1.00 \\
 & SCL & 0.00 & 0.00 & 1.00 & 1.00 & 1.00 & 0.00 & 0.00 & 1.00 & 1.00 & 1.00 & 0.00 & 0.00 & 1.00 & 1.00 & 1.00 \\
SO(1,1) & Base & 2.58 & 0.25 & 1.00 & 1.00 & 1.00 & 5.62 & 0.53 & 1.00 & 1.00 & 1.00 & 5.31 & 0.49 & 1.00 & 1.00 & 1.00 \\
 & Aug. & 2.71 & 0.28 & 1.00 & 1.00 & 1.00 & 5.44 & 0.51 & 1.00 & 1.00 & 1.00 & 5.01 & 0.47 & 1.00 & 1.00 & 1.00 \\
 & SCL & 2.66 & 0.27 & 1.00 & 1.00 & 1.00 & 1.13 & 0.11 & 1.00 & 1.00 & 1.00 & 1.83 & 0.18 & 1.00 & 1.00 & 1.00 \\
SO(3) & Base & 360 & 40.8 & 1.07 & 0.62 & 0.76 & 328 & 33.5 & 1.21 & 0.60 & 0.81 & 323 & 33.1 & 1.05 & 0.62 & 0.81 \\
 & Aug. & 66.7 & 7.8 & 0.96 & 0.97 & 0.98 & 49.7 & 4.5 & 1.01 & 1.00 & 1.00 & 44.2 & 3.9 & 0.99 & 1.01 & 1.00 \\
 & SCL & 242 & 30.3 & 0.85 & 0.75 & 0.85 & 202 & 20.7 & 0.75 & 0.79 & 0.92 & 102 & 11.1 & 0.73 & 0.93 & 0.97 \\
\midrule
\multicolumn{17}{@{}l}{\emph{Linformer}} \\
\cmidrule{1-17}
SO(2) & Base & 0.00 & 0.00 & 1.00 & 1.00 & 1.00 & 0.00 & 0.00 & 1.00 & 1.00 & 1.00 & 0.00 & 0.00 & 1.00 & 1.00 & 1.00 \\
 & Aug. & 0.00 & 0.00 & 1.00 & 1.00 & 1.00 & 0.00 & 0.00 & 1.00 & 1.00 & 1.00 & 0.00 & 0.00 & 1.00 & 1.00 & 1.00 \\
 & SCL & 0.00 & 0.00 & 1.00 & 1.00 & 1.00 & 0.00 & 0.00 & 1.00 & 1.00 & 1.00 & 0.00 & 0.00 & 1.00 & 1.00 & 1.00 \\
SO(1,1) & Base & 4.00 & 0.43 & 1.00 & 1.00 & 1.00 & 6.38 & 0.57 & 1.00 & 1.00 & 1.00 & 7.58 & 0.70 & 1.00 & 1.00 & 1.00 \\
 & Aug. & 4.13 & 0.43 & 1.00 & 1.00 & 1.00 & 6.25 & 0.58 & 1.00 & 1.00 & 1.00 & 6.37 & 0.59 & 1.00 & 1.00 & 1.00 \\
 & SCL & 2.57 & 0.25 & 1.00 & 1.00 & 1.00 & 2.05 & 0.21 & 1.00 & 1.00 & 1.00 & 6.97 & 0.66 & 1.00 & 1.00 & 1.00 \\
SO(3) & Base & 363 & 40.8 & 0.79 & 0.65 & 0.75 & 338 & 34.8 & 0.99 & 0.63 & 0.79 & 327 & 33.3 & 0.59 & 0.66 & 0.79 \\
 & Aug. & 79.7 & 9.7 & 0.95 & 0.95 & 0.98 & 77.9 & 7.3 & 1.04 & 0.97 & 0.99 & 78.3 & 7.2 & 1.08 & 0.97 & 0.99 \\
 & SCL & 270 & 32.6 & 1.12 & 0.67 & 0.83 & 226 & 23.5 & 0.74 & 0.72 & 0.92 & 181 & 18.2 & 0.73 & 0.79 & 0.94 \\
\midrule
\multicolumn{17}{@{}l}{\emph{JEDI-linear}} \\
\cmidrule{1-17}
SO(2) & Base & 0.00 & 0.00 & 1.00 & 1.00 & 1.00 & 0.00 & 0.00 & 1.00 & 1.00 & 1.00 & 0.00 & 0.00 & 1.00 & 1.00 & 1.00 \\
 & Aug. & 0.00 & 0.00 & 1.00 & 1.00 & 1.00 & 0.00 & 0.00 & 1.00 & 1.00 & 1.00 & 0.00 & 0.00 & 1.00 & 1.00 & 1.00 \\
 & SCL & 0.00 & 0.00 & 1.00 & 1.00 & 1.00 & 0.00 & 0.00 & 1.00 & 1.00 & 1.00 & 0.00 & 0.00 & 1.00 & 1.00 & 1.00 \\
SO(1,1) & Base & 3.28 & 0.33 & 1.00 & 1.00 & 1.00 & 4.67 & 0.42 & 1.00 & 1.00 & 1.00 & 4.86 & 0.44 & 1.00 & 1.00 & 1.00 \\
 & Aug. & 3.55 & 0.35 & 1.00 & 1.00 & 1.00 & 4.56 & 0.41 & 1.01 & 1.00 & 1.00 & 4.77 & 0.42 & 1.00 & 1.00 & 1.00 \\
 & SCL & 2.10 & 0.22 & 1.00 & 1.00 & 1.00 & 4.51 & 0.40 & 0.99 & 1.00 & 1.00 & 3.60 & 0.33 & 1.00 & 1.00 & 1.00 \\
SO(3) & Base & 358 & 41.1 & 0.71 & 0.65 & 0.75 & 334 & 34.6 & 0.43 & 0.63 & 0.78 & 319 & 33.1 & 0.68 & 0.62 & 0.79 \\
 & Aug. & 72.8 & 8.7 & 0.98 & 0.94 & 0.98 & 65.4 & 6.0 & 0.99 & 0.99 & 0.99 & 64.9 & 5.8 & 1.04 & 0.98 & 0.99 \\
 & SCL & 293 & 34.9 & 1.00 & 0.66 & 0.81 & 240 & 24.7 & 0.69 & 0.73 & 0.90 & 191 & 19.1 & 0.72 & 0.78 & 0.93 \\
\bottomrule
\end{tabular}

  \caption{
  As Tab.~\ref{tab:probes_cartesian}, on $[p_\mathrm{T}, \eta_\mathrm{rel}, \phi_\mathrm{rel}]$, where SO(2) leaves the inputs unchanged.
  }
  \label{tab:probes_relative}
\end{table}

\begin{table}[p]
  \centering
  \scriptsize\setlength{\tabcolsep}{2pt}
  \begin{tabular}{@{}ll *{15}{r}@{}}
\toprule
& & \multicolumn{5}{c}{$N = 16$} & \multicolumn{5}{c}{$N = 50$} & \multicolumn{5}{c}{$N = 150$} \\
\cmidrule(lr){3-7} \cmidrule(lr){8-12} \cmidrule(lr){13-17}
Model & Group & {TV} & {Flip} & {$\rho_\mathrm{B}$} & {$\rho_{1}$} & {$\rho_{10}$} & {TV} & {Flip} & {$\rho_\mathrm{B}$} & {$\rho_{1}$} & {$\rho_{10}$} & {TV} & {Flip} & {$\rho_\mathrm{B}$} & {$\rho_{1}$} & {$\rho_{10}$} \\
\midrule
LorentzNet & SO(2) & 41.3 & 5.0 & 0.99 & 1.02 & 1.00 & 38.6 & 3.4 & 0.96 & 1.02 & 1.00 & 37.1 & 3.2 & 0.98 & 1.02 & 1.00 \\
 & SO(1,1) & 66.3 & 8.0 & 0.95 & 1.05 & 1.00 & 59.1 & 5.4 & 0.92 & 1.04 & 1.00 & 57.4 & 5.2 & 0.93 & 1.04 & 1.00 \\
 & SO(3) & 56.6 & 6.9 & 0.97 & 1.04 & 1.00 & 52.5 & 4.7 & 0.94 & 1.04 & 1.00 & 50.3 & 4.5 & 0.94 & 1.04 & 1.00 \\
PELICAN & SO(2) & 2.28 & 0.23 & 1.00 & 1.00 & 1.00 & 0.43 & 0.04 & 1.00 & 1.00 & 1.00 & 4.63 & 0.45 & 1.00 & 1.00 & 1.00 \\
 & SO(1,1) & 46.7 & 5.0 & 0.92 & 1.01 & 0.99 & 35.6 & 3.2 & 0.93 & 1.00 & 1.00 & 35.8 & 3.2 & 0.92 & 1.01 & 1.00 \\
 & SO(3) & 335 & 37.4 & 0.94 & 0.64 & 0.78 & 291 & 29.5 & 1.26 & 0.64 & 0.83 & 280 & 28.5 & 0.64 & 0.68 & 0.83 \\
PELICAN$_\mathrm{Lorentz}$ & SO(2) & 49.2 & 6.0 & 0.97 & 1.04 & 1.00 & 37.8 & 3.3 & 0.95 & 1.03 & 1.00 & 27.8 & 2.4 & 0.98 & 1.02 & 1.00 \\
 & SO(1,1) & 77.8 & 9.5 & 0.94 & 1.07 & 0.99 & 58.3 & 5.3 & 0.90 & 1.05 & 1.00 & 41.8 & 3.8 & 0.98 & 1.03 & 1.00 \\
 & SO(3) & 73.6 & 8.9 & 0.95 & 1.07 & 1.00 & 54.4 & 4.9 & 0.92 & 1.05 & 1.00 & 37.1 & 3.2 & 0.98 & 1.03 & 1.00 \\
L-GATr-slim & SO(2) & 21.5 & 2.3 & 1.00 & 1.00 & 1.00 & 23.0 & 2.1 & 0.99 & 1.00 & 1.00 & 13.9 & 1.3 & 1.01 & 1.00 & 1.00 \\
 & SO(1,1) & 64.1 & 7.1 & 0.92 & 1.00 & 0.99 & 48.6 & 4.4 & 0.93 & 1.00 & 1.00 & 41.7 & 3.7 & 0.95 & 1.00 & 1.00 \\
 & SO(3) & 316 & 35.9 & 1.08 & 0.67 & 0.79 & 267 & 26.7 & 0.76 & 0.70 & 0.85 & 259 & 26.2 & 0.77 & 0.70 & 0.85 \\
L-GATr-slim$_\mathrm{Lorentz}$ & SO(2) & 45.2 & 5.4 & 1.01 & 1.00 & 1.00 & 35.2 & 3.2 & 0.99 & 1.00 & 1.00 & 51.8 & 4.8 & 0.99 & 1.00 & 1.00 \\
 & SO(1,1) & 97.5 & 11.6 & 0.95 & 1.00 & 0.99 & 65.2 & 6.1 & 0.96 & 0.99 & 0.99 & 83.9 & 7.9 & 0.91 & 0.99 & 0.99 \\
 & SO(3) & 48.6 & 5.8 & 1.00 & 0.99 & 1.00 & 36.2 & 3.3 & 0.99 & 1.00 & 1.00 & 53.3 & 4.9 & 1.00 & 1.00 & 1.00 \\
LLoCa$_\mathrm{Lorentz}$ & SO(2) & 1.20 & 0.14 & 1.00 & 1.00 & 1.00 & 3.00 & 0.26 & 1.00 & 1.00 & 1.00 & 2.17 & 0.20 & 1.00 & 1.00 & 1.00 \\
 & SO(1,1) & 2.11 & 0.24 & 1.00 & 1.00 & 1.00 & 5.04 & 0.44 & 1.00 & 1.00 & 1.00 & 3.50 & 0.31 & 1.00 & 1.00 & 1.00 \\
 & SO(3) & 1.82 & 0.21 & 1.00 & 1.00 & 1.00 & 4.68 & 0.40 & 1.00 & 1.00 & 1.00 & 3.17 & 0.29 & 1.00 & 1.00 & 1.00 \\
LLoCa$_z$ & SO(2) & 0.10 & 0.01 & 1.00 & 1.00 & 1.00 & 0.48 & 0.04 & 1.00 & 1.00 & 1.00 & 0.36 & 0.04 & 1.00 & 1.00 & 1.00 \\
 & SO(1,1) & 0.16 & 0.02 & 1.00 & 1.00 & 1.00 & 0.68 & 0.06 & 1.00 & 1.00 & 1.00 & 0.51 & 0.05 & 1.00 & 1.00 & 1.00 \\
 & SO(3) & 349 & 39.5 & 0.85 & 0.64 & 0.77 & 325 & 33.9 & 0.93 & 0.61 & 0.80 & 320 & 32.9 & 0.79 & 0.64 & 0.80 \\
LLoCa$_{\mathrm{SO}(2)}$ & SO(2) & 0.10 & 0.01 & 1.00 & 1.00 & 1.00 & 0.33 & 0.03 & 1.00 & 1.00 & 1.00 & 0.60 & 0.05 & 1.00 & 1.00 & 1.00 \\
 & SO(1,1) & 67.6 & 7.6 & 0.93 & 1.00 & 0.99 & 61.1 & 5.7 & 0.98 & 1.00 & 0.99 & 51.3 & 4.7 & 0.93 & 1.00 & 1.00 \\
 & SO(3) & 356 & 40.5 & 1.12 & 0.59 & 0.77 & 333 & 34.5 & 0.88 & 0.61 & 0.81 & 325 & 33.6 & 0.78 & 0.62 & 0.81 \\
LLoCa$_{\mathrm{SO}(3)}$ & SO(2) & 0.23 & 0.03 & 1.00 & 1.00 & 1.00 & 0.39 & 0.04 & 1.00 & 1.00 & 1.00 & 0.54 & 0.05 & 1.00 & 1.00 & 1.00 \\
 & SO(1,1) & 96.3 & 11.7 & 0.97 & 0.98 & 0.98 & 72.4 & 6.9 & 0.97 & 0.99 & 0.99 & 69.0 & 6.4 & 0.97 & 0.99 & 0.99 \\
 & SO(3) & 0.35 & 0.04 & 1.00 & 1.00 & 1.00 & 0.58 & 0.05 & 1.00 & 1.00 & 1.00 & 0.73 & 0.07 & 1.00 & 1.00 & 1.00 \\
\midrule
Lifted vector neurons & SO(2) & 0.00 & 0.00 & 1.00 & 1.00 & 1.00 & 0.00 & 0.00 & 1.00 & 1.00 & 1.00 & 0.00 & 0.00 & 1.00 & 1.00 & 1.00 \\
 & SO(1,1) & 0.22 & 0.02 & 1.00 & 1.00 & 1.00 & 2.39 & 0.21 & 0.99 & 1.00 & 1.00 & 2.71 & 0.24 & 0.99 & 1.00 & 1.00 \\
 & SO(3) & 340 & 38.2 & 0.76 & 0.66 & 0.77 & 308 & 31.7 & 0.41 & 0.67 & 0.80 & 298 & 30.6 & 0.49 & 0.67 & 0.81 \\
DeepSets + moments & SO(2) & 0.00 & 0.00 & 1.00 & 1.00 & 1.00 & 0.00 & 0.00 & 1.00 & 1.00 & 1.00 & 0.00 & 0.00 & 1.00 & 1.00 & 1.00 \\
 & SO(1,1) & 2.73 & 0.29 & 1.00 & 1.00 & 1.00 & 4.57 & 0.42 & 0.99 & 1.00 & 1.00 & 4.53 & 0.41 & 1.00 & 1.00 & 1.00 \\
 & SO(3) & 358 & 40.2 & 0.81 & 0.67 & 0.75 & 314 & 32.3 & 0.30 & 0.66 & 0.80 & 324 & 33.5 & 0.24 & 0.67 & 0.78 \\
JEDI-linear + moments & SO(2) & 0.00 & 0.00 & 1.00 & 1.00 & 1.00 & 0.00 & 0.00 & 1.00 & 1.00 & 1.00 & 0.00 & 0.00 & 1.00 & 1.00 & 1.00 \\
 & SO(1,1) & 1.96 & 0.21 & 1.00 & 1.00 & 1.00 & 5.22 & 0.46 & 1.00 & 1.00 & 1.00 & 4.82 & 0.44 & 1.00 & 1.00 & 1.00 \\
 & SO(3) & 352 & 39.9 & 1.00 & 0.66 & 0.76 & 329 & 34.1 & 0.39 & 0.67 & 0.78 & 322 & 33.4 & 0.25 & 0.66 & 0.79 \\
Moments only MLP & SO(2) & 0.00 & 0.00 & 1.00 & 1.00 & 1.00 & 0.00 & 0.00 & 1.00 & 1.00 & 1.00 & 0.00 & 0.00 & 1.00 & 1.00 & 1.00 \\
 & SO(1,1) & 0.19 & 0.02 & 1.00 & 1.00 & 1.00 & 2.68 & 0.22 & 1.00 & 1.00 & 1.00 & 3.21 & 0.25 & 1.00 & 1.00 & 1.00 \\
 & SO(3) & 350 & 41.1 & 0.87 & 0.69 & 0.75 & 327 & 34.6 & 0.59 & 0.65 & 0.79 & 319 & 33.4 & 0.38 & 0.65 & 0.79 \\
\bottomrule
\end{tabular}

  \caption{
  Probe figures of the symmetry-embedded and moment models, as in Tab.~\ref{tab:probes_cartesian}.
  Under an exact group (Tabs.~\ref{tab:embedded} and~\ref{tab:moments}) they measure finite precision, as Sec.~\ref{sec:methods} describes.
  }
  \label{tab:probes_embedded}
\end{table}

\clearpage

\section{Top-tagging replica}
\label{app:top}

We repeat the measurements on the top-tagging reference dataset~\cite{Kasieczka:2019zenodo, Kasieczka:2019dbj} of QCD jets and hadronic top jets: 1\,211\,000 training, 403\,000 validation and 404\,000 test jets of up to 200 constituents.
We keep $N = 100$ constituents, which truncates 0.5\,\% of the jets.
Accuracy is the share of correctly tagged jets, and the AUC and the rejection at $\varepsilon_\mathrm{S} = 30\,\%$ are those of top against QCD.

\paragraph{Recipes.}
The LorentzNet, PELICAN, L-GATr-slim and LLoCa models train on their published recipes~\cite{Gong:2022lye, Bogatskiy:2022czk, Bogatskiy:2023nnw, Petitjean:2025zjf, Favaro:2025pgz}, and a variant with no published setting takes that of its partner.
The ports copy the published widths and optimisation but not the inputs: LorentzNet has no beams, L-GATr-slim and LLoCa have no scalar features, and LLoCa has no rest-frame boost and no spurions in its frames.
PELICAN has 179\,023 parameters against the reference's 48\,k, since the port does not factorise the aggregation weights.
The two L-GATr-slim models train in full float32, consistent with their reference.
The five FPGA architectures in all regimes and representations, the moment models and the LVN are searched for 100 trials of 50 epochs, the first trial being their \texttt{hls4ml} optimum at $N = 150$, and otherwise follow Sec.~\ref{sec:methods}.
Their spaces reach one step beyond those of Tab.~\ref{tab:spaces}, with learning rates above $5 \times 10^{-3}$, and 63 of the 109 optima still sit at an edge, almost always at the top of a size, so these networks are no longer trigger-sized.
Five JetFormer folds were resumed from their best checkpoints after a lost node.

\paragraph{Calibration.}
PELICAN and L-GATr-slim reproduce their papers (Tab.~\ref{tab:top_calibration}).
LorentzNet and LLoCa sit 0.26 and 0.42 points in accuracy and 25\,\% and 32\,\% in rejection below theirs.
Both run here without the symmetry breaking of their references and land where unbroken networks land: L-GATr without beam and time vectors reaches an AUC of 0.9846 and a rejection of 1494~\cite{Brehmer:2024yqw}, and our LLoCa$_\mathrm{Lorentz}$ 0.9846 and 1454.

\paragraph{Transfer.}
The role of the inputs transfers (Tab.~\ref{tab:top_grid}).
The FPGA architectures gain 0.3 to 4.0 points on the cylindrical-relative representation over the Cartesian one, and up to 3.2 points over the cylindrical one, on which JetFormer is again level.
So does the small effect of learning a symmetry: a regime moves accuracy by $-0.4$ to $+0.6$ points on the relative coordinates and by $-0.8$ to $+1.8$ points on the others, except for JetFormer under SO(3) augmentation on the Cartesian set, whose collapse is reported.
Exactness~under the beam boost still costs nothing, with LLoCa$_z$ at 93.60\,\% and LLoCa$_{\mathrm{SO}(2)}$ at 93.59\,\%.
Two findings do not transfer.
The full Lorentz group costs PELICAN and L-GATr-slim only 0.24 and 0.67 points, and LLoCa's four frames lie within 0.15 points of one another, so the Lorentz-exact models, at 93.51\,\% to 93.96\,\%, match the best FPGA baseline, JetFormer's 93.56\,\%.
The moments add nothing here: DeepSets and JEDI-linear reach 93.11\,\% and 93.09\,\% on their own and 93.03\,\% and 93.06\,\% with them, level with the LVN's 93.04\,\%.

The ceiling depends on the metric.
We quote the taggers on expert variables from the literature~\cite{Kasieczka:2019dbj, Bogatskiy:2023nnw}.
They sit about one accuracy point below PELICAN and L-GATr-slim, as on \texttt{hls4ml}, but at least a factor of 1.6 below them in rejection, where \texttt{hls4ml} gives 1.4.

\paragraph{FPGA.}
Tab.~\ref{tab:top_fpga} repeats the comparison of Sec.~\ref{sec:fpga} at $N = 100$; JEDI-linear's paper has no top-tagging design to compare with.
The angles are measured from the kept constituents, whose axis is the full jet's for 99.5\,\% of the jets, so the two settings differ in their input words alone.
Each LVN design is the best one-block network with a 32-unit head of a 100-trial search, fine-tuned~as~in~Sec.~\ref{sec:fpga_training}.
The~LVN~leads by 0.2 and 0.1 points for 1679 and 2144 DSPs, with rejections that agree within~uncertainty.
On~trained~input features, both designs exceed 100\,ns in Vivado, although \texttt{alkaid} estimates them at 90 and 95\,ns.
Every LVN fine-tuning collapses by epoch 300, shortly after a learning-rate restart, so its picks come from early epochs.

\begin{table}[t]
  \centering
  \footnotesize\setlength{\tabcolsep}{4pt}
  \begin{tabular}{@{}l S[table-format=2.2(2)] S[table-format=1.4(2)] S[table-format=4.0(3)] S[table-format=2.2] S[table-format=1.4] S[table-format=4.0(3)]@{}}
\toprule
& \multicolumn{3}{c}{Ours} & \multicolumn{3}{c}{Published} \\
\cmidrule(lr){2-4} \cmidrule(lr){5-7}
Model & {Acc.\ (\%)} & {AUC} & {$1/\varepsilon_\mathrm{B}$} & {Acc.\ (\%)} & {AUC} & {$1/\varepsilon_\mathrm{B}$} \\
\midrule
LorentzNet & 93.94(2) & 0.9855(1) & 1644(64) & 94.2 & 0.9868 & 2195(173) \\
PELICAN & 94.20(1) & 0.9868(0) & 2038(81) & 94.24 & 0.9868 & 2148(125) \\
PELICAN$_\mathrm{Lorentz}$ & 93.96(9) & 0.9856(4) & 1688(180) & {--} & {--} & {--} \\
L-GATr-slim & 94.18(1) & 0.9868(0) & 2209(107) & 94.20 & 0.9869 & 2264(93) \\
L-GATr-slim$_\mathrm{Lorentz}$ & 93.51(5) & 0.9836(2) & 1368(8) & {--} & {--} & {--} \\
LLoCa$_\mathrm{Lorentz}$ & 93.74(5) & 0.9846(3) & 1454(82) & 94.16 & 0.9866 & 2150(130) \\
LLoCa$_z$ & 93.60(12) & 0.9837(6) & 1083(73) & {--} & {--} & {--} \\
LLoCa$_{\mathrm{SO}(2)}$ & 93.59(6) & 0.9836(3) & 1000(58) & {--} & {--} & {--} \\
LLoCa$_{\mathrm{SO}(3)}$ & 93.66(8) & 0.9842(5) & 1296(116) & {--} & {--} & {--} \\
\midrule
DeepSets + moments & 93.03(1) & 0.9810(1) & 837(25) & {--} & {--} & {--} \\
JEDI-linear + moments & 93.06(3) & 0.9808(1) & 765(41) & {--} & {--} & {--} \\
Moments only MLP & 92.82(2) & 0.9798(1) & 764(29) & {--} & {--} & {--} \\
Lifted vector neurons & 93.04(2) & 0.9807(2) & 765(57) & {--} & {--} & {--} \\
\midrule
$N$-subjettiness DNN & {--} & {--} & {--} & 92.9 & 0.981 & 867(15) \\
Linear EFPs & {--} & {--} & {--} & 93.2 & 0.980 & 384 \\
BIP (MLP) & {--} & {--} & {--} & 93.1 & 0.981 & 853(68) \\
DisCo-FFS & {--} & {--} & {--} & {--} & 0.982 & 1249(43) \\
\bottomrule
\end{tabular}

  \caption{
  The models on the top-tagging dataset at $N = 100$, as means over the five folds with the sample standard deviation in the last digits, beside the published figures of the recipe they follow.
  The last block quotes the taggers on expert variables.
  Published figures: LorentzNet~\cite{Gong:2022lye}, PELICAN at 48\,k parameters~\cite{Bogatskiy:2023nnw}, L-GATr-slim~\cite{Petitjean:2025zjf}, the LLoCa-Transformer~\cite{Favaro:2025pgz}, the 8-body $N$-subjettiness DNN and linear EFPs~\cite{Kasieczka:2019dbj}, and BIP and DisCo-FFS as quoted in Ref.~\cite{Bogatskiy:2023nnw}.
  }
  \label{tab:top_calibration}
\end{table}

\begin{table}[p]
  \centering
  \scriptsize\setlength{\tabcolsep}{2.5pt}
  \begin{tabular}{@{}ll *{3}{S[table-format=2.2(3)] S[table-format=4.0(3)] r}@{}}
\toprule
& & \multicolumn{3}{c}{$[p_x, p_y, p_z, E]$} & \multicolumn{3}{c}{$[p_\mathrm{T}, \eta, \phi]$} & \multicolumn{3}{c}{$[p_\mathrm{T}, \eta_\mathrm{rel}, \phi_\mathrm{rel}]$} \\
\cmidrule(lr){3-5} \cmidrule(lr){6-8} \cmidrule(lr){9-11}
Group & Regime & {Acc.\ (\%)} & {$1/\varepsilon_\mathrm{B}$} & {TV} & {Acc.\ (\%)} & {$1/\varepsilon_\mathrm{B}$} & {TV} & {Acc.\ (\%)} & {$1/\varepsilon_\mathrm{B}$} & {TV} \\
\midrule
\multicolumn{11}{@{}l}{\emph{DeepSets}} \\
\cmidrule{1-11}
SO(2) & Base & 89.10(29) & 89(11) & 49.5 & 89.92(4) & 117(1) & 33.5 & 93.11(2) & 824(35) & 0.00 \\
 & Aug. & 89.34(4) & 69(7) & 36.2 & 90.00(10) & 138(11) & 33.3 & 93.07(4) & 859(44) & 0.00 \\
 & SCL & 89.01(37) & 72(5) & 43.0 & 90.26(4) & 169(6) & 27.2 & 93.07(4) & 828(49) & 0.00 \\
SO(1,1) & Base & 89.10(29) & 89(11) & 56.2 & 89.92(4) & 117(1) & 28.2 & 93.11(2) & 824(35) & 6.96 \\
 & Aug. & 88.87(45) & 62(4) & 46.6 & 90.06(3) & 138(10) & 9.71 & 93.16(4) & 872(47) & 6.22 \\
 & SCL & 89.20(30) & 62(5) & 45.8 & 90.18(9) & 159(16) & 18.9 & 93.11(1) & 835(38) & 7.15 \\
SO(3) & Base & 89.10(29) & 89(11) & 123 & 89.92(4) & 117(1) & 172 & 93.11(2) & 824(35) & 146 \\
 & Aug. & 89.12(2) & 77(4) & 54.7 & 89.16(6) & 56(2) & 47.9 & 92.81(23) & 772(70) & 29.6 \\
 & SCL & 89.22(30) & 65(9) & 82.5 & 89.89(3) & 126(4) & 108 & 93.16(5) & 899(37) & 31.5 \\
\midrule
\multicolumn{11}{@{}l}{\emph{MLP}} \\
\cmidrule{1-11}
SO(2) & Base & 89.55(5) & 93(2) & 33.4 & 89.81(5) & 152(6) & 57.1 & 91.80(10) & 443(49) & 0.00 \\
 & Aug. & 90.57(14) & 259(30) & 46.4 & 90.86(10) & 311(16) & 40.9 & 91.63(16) & 372(28) & 0.00 \\
 & SCL & 89.84(6) & 102(7) & 35.5 & 90.49(7) & 239(9) & 49.7 & 91.57(4) & 388(25) & 0.00 \\
SO(1,1) & Base & 89.55(5) & 93(2) & 54.4 & 89.81(5) & 152(6) & 18.3 & 91.80(10) & 443(49) & 3.06 \\
 & Aug. & 89.48(16) & 128(16) & 33.9 & 90.05(15) & 229(21) & 11.4 & 91.42(5) & 371(11) & 2.40 \\
 & SCL & 89.04(6) & 100(6) & 31.4 & 90.49(4) & 229(20) & 4.14 & 91.83(24) & 417(47) & 0.21 \\
SO(3) & Base & 89.55(5) & 93(2) & 157 & 89.81(5) & 152(6) & 167 & 91.80(10) & 443(49) & 142 \\
 & Aug. & 89.55(3) & 90(1) & 33.2 & 90.81(4) & 342(17) & 63.3 & 92.44(4) & 612(29) & 38.1 \\
 & SCL & 89.64(8) & 120(5) & 56.8 & 90.17(3) & 215(12) & 58.1 & 92.24(3) & 257(25) & 24.7 \\
\midrule
\multicolumn{11}{@{}l}{\emph{JetFormer}} \\
\cmidrule{1-11}
SO(2) & Base & 93.20(32) & 880(84) & 28.7 & 93.56(10) & 1030(72) & 18.5 & 93.53(13) & 1122(156) & 0.00 \\
 & Aug. & 93.43(97) & 1314(456) & 16.2 & 93.52(12) & 1043(119) & 13.3 & 93.68(35) & 1393(357) & 0.00 \\
 & SCL & 93.38(8) & 976(90) & 21.1 & 93.49(5) & 980(82) & 8.00 & 93.63(12) & 1304(179) & 0.00 \\
SO(1,1) & Base & 93.20(32) & 880(84) & 18.7 & 93.56(10) & 1030(72) & 11.6 & 93.53(13) & 1122(156) & 3.45 \\
 & Aug. & 93.38(31) & 1011(176) & 9.54 & 93.14(44) & 881(201) & 4.97 & 93.77(15) & 1411(175) & 2.75 \\
 & SCL & 93.33(6) & 915(68) & 13.3 & 93.38(4) & 906(36) & 5.67 & 93.58(5) & 1201(103) & 2.61 \\
SO(3) & Base & 93.20(32) & 880(84) & 57.1 & 93.56(10) & 1030(72) & 87.7 & 93.53(13) & 1122(156) & 107 \\
 & Aug. & 80.9(118) & 528(709) & 44.1 & 93.18(24) & 909(96) & 31.4 & 93.80(17) & 1474(164) & 19.0 \\
 & SCL & 93.15(5) & 786(72) & 33.9 & 93.95(2) & 891(51) & 11.1 & 93.91(5) & 1123(68) & 9.89 \\
\midrule
\multicolumn{11}{@{}l}{\emph{Linformer}} \\
\cmidrule{1-11}
SO(2) & Base & 92.22(6) & 593(44) & 32.8 & 92.74(2) & 719(27) & 30.5 & 93.15(4) & 839(18) & 0.00 \\
 & Aug. & 91.88(47) & 525(60) & 31.1 & 92.85(5) & 821(21) & 25.4 & 93.08(3) & 909(75) & 0.00 \\
 & SCL & 92.78(17) & 685(19) & 15.1 & 92.68(7) & 680(49) & 28.2 & 93.15(3) & 882(28) & 0.00 \\
SO(1,1) & Base & 92.22(6) & 593(44) & 26.2 & 92.74(2) & 719(27) & 14.4 & 93.15(4) & 839(18) & 5.39 \\
 & Aug. & 92.34(25) & 607(60) & 13.6 & 92.78(5) & 756(24) & 7.56 & 93.12(3) & 883(31) & 4.95 \\
 & SCL & 92.69(29) & 676(69) & 7.36 & 92.78(8) & 748(63) & 4.65 & 93.13(2) & 882(64) & 3.74 \\
SO(3) & Base & 92.22(6) & 593(44) & 165 & 92.74(2) & 719(27) & 142 & 93.15(4) & 839(18) & 165 \\
 & Aug. & 92.30(27) & 588(80) & 31.6 & 92.72(7) & 762(44) & 38.0 & 93.23(2) & 999(71) & 27.1 \\
 & SCL & 92.11(10) & 489(33) & 56.1 & 92.73(7) & 653(67) & 41.2 & 93.23(2) & 776(30) & 29.2 \\
\midrule
\multicolumn{11}{@{}l}{\emph{JEDI-linear}} \\
\cmidrule{1-11}
SO(2) & Base & 90.11(29) & 176(18) & 45.8 & 92.00(4) & 491(15) & 36.8 & 93.09(2) & 840(55) & 0.00 \\
 & Aug. & 90.51(8) & 219(6) & 38.2 & 92.47(6) & 617(33) & 29.6 & 93.13(4) & 855(50) & 0.00 \\
 & SCL & 91.35(54) & 330(99) & 37.7 & 92.12(7) & 529(13) & 36.5 & 93.10(5) & 819(52) & 0.00 \\
SO(1,1) & Base & 90.11(29) & 176(18) & 48.7 & 92.00(4) & 491(15) & 34.4 & 93.09(2) & 840(55) & 6.50 \\
 & Aug. & 91.90(40) & 506(45) & 35.8 & 92.11(11) & 526(53) & 22.2 & 93.14(3) & 876(63) & 5.23 \\
 & SCL & 91.03(38) & 307(106) & 41.0 & 92.07(5) & 523(27) & 31.5 & 93.08(3) & 803(51) & 3.95 \\
SO(3) & Base & 90.11(29) & 176(18) & 136 & 92.00(4) & 491(15) & 138 & 93.09(2) & 840(55) & 141 \\
 & Aug. & 90.24(11) & 158(8) & 50.7 & 92.29(5) & 595(30) & 45.5 & 93.15(2) & 935(26) & 23.2 \\
 & SCL & 91.64(33) & 378(62) & 74.4 & 92.41(7) & 442(36) & 44.3 & 93.09(3) & 847(27) & 44.4 \\
\bottomrule
\end{tabular}

  \caption{
  The five FPGA architectures on the top-tagging dataset at $N = 100$.
  Rows as in Tab.~\ref{tab:probes_cartesian}.
  Accuracy and rejection carry the sample standard deviation over the folds in the last digits; TV in units of $10^{-3}$, under the group of the row.
  }
  \label{tab:top_grid}
\end{table}

\begin{table}[t]
  \centering
  \footnotesize\setlength{\tabcolsep}{3pt}
  \begin{tabular}{@{}ll S[table-format=2.2] S[table-format=2.2(1)] S[table-format=1.4] S[table-format=3.0(2)] S[table-format=2.0] S[table-format=3.1] S[table-format=3.0] S[table-format=4.0] S[table-format=3.0]@{}}
\toprule
Inputs & Model & {Acc.\ (\%)} & {Folds (\%)} & {AUC} & {$1/\varepsilon_\mathrm{B}$} & {Cycles} & {Lat.\ (ns)} & {LUT (k)} & {DSP} & {EBOPs (k)} \\
\midrule
trigger & JEDI-linear & 92.80 & 92.81(3) & 0.9798 & 758(25) & 17 & 85.3 & 189 & 0 & 309 \\
 & LVN & 93.01 & 92.99(4) & 0.9804 & 781(24) & 18 & 92.3 & 200 & 1679 & 423 \\
\midrule
trained & JEDI-linear & 92.87 & 92.89(3) & 0.9801 & 803(35) & 18 & 104.1 & 332 & 0 & 518 \\
 & LVN & 92.98 & 93.01(3) & 0.9805 & 755(34) & 19 & 106.8 & 298 & 2144 & 659 \\
\bottomrule
\end{tabular}

  \caption{
  The quantised JEDI-linear and LVN designs on the top-tagging dataset at $N = 100$, with fixed trigger words and with words of trained widths, each the most accurate of its training under 100\,ns by \texttt{alkaid}'s estimate.
  Acc., cycles, latency, LUTs, DSPs and EBOPs: the model trained on the dataset's own split; Folds, AUC and rejection: over the five folds.
  }
  \label{tab:top_fpga}
\end{table}

\clearpage

\section{Ports and recipes}
\label{app:ports}

Tab.~\ref{tab:costs} gives the size and cost of every model and Tab.~\ref{tab:spaces} the search spaces.

\paragraph{Protocol.}
The FPGA architectures, the symmetry-embedded models and the LVN make 345 configurations, each trained six times; the moment and jet-level models add 13.
PELICAN$_\mathrm{Lorentz}$ at $N = 150$ has no search of its own and takes the optimum of PELICAN, whose best eight trials share one corner of the space.
Where parallel workers overran a study, we take the best of its first 200 completed trials.
Over 200 epochs, the models on a plateau schedule gain on average 1.4 to 3.7 points on their 50-epoch study bests on the Cartesian and cylindrical representations and 0.3 to 0.7 points on the relative one; those on a one-cycle schedule lose 0.03 to 0.66 points.

\paragraph{Training.}
DeepSets, the MLP, the Linformer, JEDI-linear and LorentzNet train with Adam, and the others with AdamW; gradients are clipped at norm 1.
These models and PELICAN divide the learning rate by ten after a plateau of 80 epochs in validation accuracy, whereas JetFormer, L-GATr-slim, LLoCa and the LVN follow a one-cycle schedule.
A batch contains 2048 jets, except at $N = 50$ and 150 for LorentzNet (1024 and 512), PELICAN (512 and 128), L-GATr-slim (1024 and 256) and LLoCa (1024 and 512).

\paragraph{Departures from the references.}
LorentzNet bounds its coordinate update with a tanh gate, since the reference's per-component clamp breaks the equivariance on our jets.
PELICAN is a rewrite of the general classifier of Ref.~\cite{Bogatskiy:2023nnw}, without its factorised aggregation weights.
L-GATr-slim and LLoCa wrap the packages \texttt{lgatr} and \texttt{lloca}, both at version 2.0.0.
LLoCa runs its frames network on the real constituents alone, in float64, and averages its outputs over them, since a global token with a fixed frame would break the exact group.
JetFormer normalises with layer norm throughout.
The Linformer has the layers of Ref.~\cite{Laatu:2025xsw} in the block layout of its authors' public example, as the paper gives none.
The floating-point JEDI-linear has no batch normalisation and pools over the real constituents; its quantised port in Sec.~\ref{sec:fpga} follows Ref.~\cite{Que:2025mhf}.

\begin{table}[h]
  \centering
  \scriptsize\setlength{\tabcolsep}{2.5pt}
  \begin{tabular}{@{}ll *{9}{r}@{}}
\toprule
& & \multicolumn{3}{c}{$N = 16$} & \multicolumn{3}{c}{$N = 50$} & \multicolumn{3}{c}{$N = 150$} \\
\cmidrule(lr){3-5} \cmidrule(lr){6-8} \cmidrule(lr){9-11}
Model & Inputs & {Par.\ (k)} & {FLOPs} & {EBOPs} & {Par.\ (k)} & {FLOPs} & {EBOPs} & {Par.\ (k)} & {FLOPs} & {EBOPs} \\
\midrule
DeepSets & relative & 15.0 & $2.8\times 10^{5}$ & $9.1\times 10^{6}$ & 10.9 & $6.4\times 10^{5}$ & $2.1\times 10^{7}$ & 10.9 & $1.9\times 10^{6}$ & $6.2\times 10^{7}$ \\
MLP & relative & 17.2 & $3.3\times 10^{4}$ & $1.1\times 10^{6}$ & 30.3 & $5.9\times 10^{4}$ & $1.9\times 10^{6}$ & 68.7 & $1.4\times 10^{5}$ & $4.4\times 10^{6}$ \\
JetFormer & relative & 57.2 & $2.1\times 10^{6}$ & $6.6\times 10^{7}$ & 299.5 & $3.4\times 10^{7}$ & $1.1\times 10^{9}$ & 299.5 & $1.2\times 10^{8}$ & $4.0\times 10^{9}$ \\
Linformer & relative & 38.0 & $1.0\times 10^{6}$ & $3.2\times 10^{7}$ & 22.4 & $1.3\times 10^{6}$ & $4.3\times 10^{7}$ & 42.8 & $8.2\times 10^{6}$ & $2.6\times 10^{8}$ \\
JEDI-linear & relative & 55.8 & $1.1\times 10^{6}$ & $3.6\times 10^{7}$ & 60.5 & $3.4\times 10^{6}$ & $1.1\times 10^{8}$ & 60.5 & $1.0\times 10^{7}$ & $3.2\times 10^{8}$ \\
\midrule
LorentzNet & Cartesian & 223.8 & $6.1\times 10^{7}$ & $2.0\times 10^{9}$ & 223.8 & $6.0\times 10^{8}$ & $1.9\times 10^{10}$ & 223.8 & $5.4\times 10^{9}$ & $1.8\times 10^{11}$ \\
PELICAN & Cartesian & 104.8 & $1.5\times 10^{7}$ & $4.9\times 10^{8}$ & 104.8 & $1.1\times 10^{8}$ & $3.7\times 10^{9}$ & 104.8 & $9.2\times 10^{8}$ & $3.0\times 10^{10}$ \\
PELICAN$_\mathrm{Lorentz}$ & Cartesian & 75.5 & $8.5\times 10^{6}$ & $2.8\times 10^{8}$ & 104.8 & $1.0\times 10^{8}$ & $3.4\times 10^{9}$ & 104.8 & $9.0\times 10^{8}$ & $3.0\times 10^{10}$ \\
L-GATr-slim & Cartesian & 646.4 & $4.7\times 10^{7}$ & $1.6\times 10^{9}$ & 2030.5 & $3.3\times 10^{8}$ & $1.1\times 10^{10}$ & 535.4 & $3.4\times 10^{8}$ & $1.1\times 10^{10}$ \\
L-GATr-slim$_\mathrm{Lorentz}$ & Cartesian & 274.4 & $2.6\times 10^{7}$ & $9.0\times 10^{8}$ & 1264.1 & $2.0\times 10^{8}$ & $6.6\times 10^{9}$ & 1042.7 & $7.4\times 10^{8}$ & $2.5\times 10^{10}$ \\
LLoCa$_\mathrm{Lorentz}$ & Cartesian & 68.9 & $2.9\times 10^{6}$ & $9.8\times 10^{7}$ & 101.7 & $1.5\times 10^{7}$ & $5.1\times 10^{8}$ & 338.7 & $2.0\times 10^{8}$ & $6.6\times 10^{9}$ \\
LLoCa$_z$ & Cartesian & 152.4 & $5.7\times 10^{6}$ & $1.9\times 10^{8}$ & 337.8 & $4.0\times 10^{7}$ & $1.3\times 10^{9}$ & 597.4 & $3.0\times 10^{8}$ & $9.6\times 10^{9}$ \\
LLoCa$_{\mathrm{SO}(2)}$ & Cartesian & 598.5 & $2.0\times 10^{7}$ & $6.6\times 10^{8}$ & 403.6 & $6.8\times 10^{7}$ & $2.2\times 10^{9}$ & 57.9 & $5.5\times 10^{7}$ & $1.8\times 10^{9}$ \\
LLoCa$_{\mathrm{SO}(3)}$ & Cartesian & 201.1 & $7.2\times 10^{6}$ & $2.4\times 10^{8}$ & 897.0 & $1.2\times 10^{8}$ & $3.8\times 10^{9}$ & 403.7 & $3.8\times 10^{8}$ & $1.2\times 10^{10}$ \\
\midrule
Lifted vector neurons & cylindrical & 15.7 & $5.0\times 10^{4}$ & $1.7\times 10^{6}$ & 31.6 & $1.5\times 10^{5}$ & $5.0\times 10^{6}$ & 49.0 & $5.4\times 10^{5}$ & $1.9\times 10^{7}$ \\
DeepSets + moments & relative & 16.6 & $2.9\times 10^{5}$ & $9.4\times 10^{6}$ & 16.6 & $8.7\times 10^{5}$ & $2.8\times 10^{7}$ & 16.6 & $2.6\times 10^{6}$ & $8.3\times 10^{7}$ \\
JEDI-linear + moments & relative & 61.3 & $1.1\times 10^{6}$ & $3.6\times 10^{7}$ & 62.2 & $3.4\times 10^{6}$ & $1.1\times 10^{8}$ & 62.2 & $1.0\times 10^{7}$ & $3.3\times 10^{8}$ \\
Moments only MLP & relative & 4.0 & $1.3\times 10^{4}$ & $4.5\times 10^{5}$ & 4.0 & $2.0\times 10^{4}$ & $7.3\times 10^{5}$ & 4.0 & $4.0\times 10^{4}$ & $1.6\times 10^{6}$ \\
\midrule
MLP, 53 observables & jet level & {--} & {--} & {--} & {--} & {--} & {--} & 17.9 & $3.4\times 10^{4}$ & $1.1\times 10^{6}$ \\
MLP, 52 observables & jet level & {--} & {--} & {--} & {--} & {--} & {--} & 55.9 & $1.1\times 10^{5}$ & $3.5\times 10^{6}$ \\
\bottomrule
\end{tabular}

  \caption{
  Parameters, FLOPs and EBOPs per jet, counted as in Sec.~\ref{sec:eval_metrics}, of the baseline of every model; another regime or representation of an FPGA architecture has an optimum of its own.
  The jet-level costs leave out the computation of the observables, and the BDTs have no such count.
  }
  \label{tab:costs}
\end{table}

\begin{table}[t]
  \centering
  \footnotesize
  \begin{tabular}{@{}p{0.2\linewidth}p{0.77\linewidth}@{}}
    \toprule
    Model & Choices \\
    \midrule
    DeepSets & $\phi$: [16,16], [32,32], [32,32,32], [64,32,32], [64,64,32], [64,64,64], [128,64,32]; $\rho$: [16], [32], [32,16], [32,32,16], [64,32]; pool \\
    MLP & layers: [32,16], [64,32], [64,64,32], [128,64,32], [128,128,64], [256,128,64]; batch norm or none \\
    JetFormer & width: 16, 32, 48, 64, 96; heads: 1, 2, 4; blocks: 1--4; dropout \\
    Linformer & width: 16, 24, 32, 48, 64; projection: 2, 4, 8; feed-forward: 16, 32, 64, 128; head: [16], [32], [32,16], [32,32,16], [64,32], [32,32,32]; pool; batch norm or none \\
    JEDI-linear & width: 16, 32, 64, 128; head: [16], [32], [32,16], [32,32,16], [64,32], [64,32,16]; pool \\
    LorentzNet & width: 16, 24, 32, 48, 72; blocks: 2, 3, 4, 6; $c$: log-uniform on $[10^{-4}, 1]$; dropout \\
    PELICAN & blocks: 1, 2, 3, 5; width: 3, 6, 10, 15, 25, 35; messages: 0, 6, 15, 35; dropout: 0, 0.025, 0.1 \\
    L-GATr-slim & blocks: 2, 4, 6, 8, 12; vector channels: 8, 16, 32; scalar channels: 32, 64, 96; heads: 2, 4, 8; MLP ratio: 2, 4; dropout \\
    LLoCa & blocks: 2, 4, 6, 8, 12; heads: 2, 4, 8; attention scalars: 4, 8; attention vectors: 1, 2; MLP factor: 2, 4; frames network: 16, 32, 64; dropout \\
    LVN & blocks: 1, 2, 3; vector channels: 8, 16, 32; scalar channels: 32, 64, 128; forms: 8, 16, 32; tensor invariants: 1, 2, 4; stream: 8, 16, 32; head: [32], [64,32], [128,64]; dropout \\
    BDT & learning rate: log-uniform on $[0.01, 0.3]$; leaves: 15, 31, 63, 127, 255; depth: 6, 12, unlimited; minimum leaf: 20, 100, 500; L2: 0, 0.1, 1; feature share: 0.5, 1 \\
    \bottomrule
  \end{tabular}
  \caption{
  The search spaces on \texttt{hls4ml}.
  The moment models add the moment set of Sec.~\ref{sec:vn} to the space of their parent, and the jet-level MLPs take that of the MLP.
  Pool: sum, maximum, or sum over $N$; dropout: 0, 0.1, 0.2 unless stated.
  The learning rate is log-uniform on $[10^{-4}, 10^{-2}]$ for DeepSets, the MLP, the Linformer, JEDI-linear and their moment variants, and on $[10^{-4}, 5 \times 10^{-3}]$ for the others.
  The weight decay is chosen from 0, $10^{-7}$, $10^{-6}$, $10^{-5}$, $10^{-4}$ for the former and from 0, $10^{-4}$, $10^{-3}$, $10^{-2}$, $5 \times 10^{-2}$ for JetFormer, L-GATr-slim, LLoCa and the LVN; LorentzNet takes 0, $10^{-7}$, $10^{-6}$, $10^{-5}$ and PELICAN 0, $10^{-5}$, $10^{-3}$, $5 \times 10^{-3}$.
  }
  \label{tab:spaces}
\end{table}

\clearpage

\section{FPGA details}
\label{app:fpga}

The candidate checkpoints of a run, which Sec.~\ref{sec:fpga} re-evaluates, lie on the Pareto front of the accuracy logged during training against the EBOPs: no other checkpoint of the run has both a higher accuracy and fewer EBOPs.
We take the union of the fronts of the logged validation and training accuracies, keeping accuracies above 50\,\%.

\paragraph{Reproducing JEDI-linear.}
We reproduce the designs of Table~II of Ref.~\cite{Que:2025mhf}, which, like the LVN, sort the constituents by descending $p_\mathrm{T}$ and give each slot its own bit widths.
They read the full-axis inputs of Sec.~\ref{sec:fpga_training} through input words of trained widths, 7 to 11 bits, and leave the logits unquantised; our port follows this contract.
To compare with them, a second rule picks the checkpoint nearest the published EBOPs.
The LVN is not picked this way: it collapses before reaching these EBOPs, and EBOPs do not price the DSPs that compute its products of two variables.
In fold means (Tab.~\ref{tab:fpga_repro}), our port reaches $71.38 \pm 0.58\,\%$ against the published 71.95\,\% at $N = 16$, and 80.52\,\% and 81.00\,\% at $N = 50$ and 150, against 80.9\,\% for the published designs at $N = 64$ and 128 and 78.0\,\% at $N = 32$, in fewer LUTs at similar latency.
The published designs miss their 2\,ns clock target, and Tab.~\ref{tab:fpga_repro} quotes their latency at the achieved period, as it does ours.
JEDI-linear's own implementation flow, with a register after every two adders at 2\,ns, changes the latency of either architecture by at most 15\,\%, so JEDI-linear's speed comes from its shallow network. 
Against JEDI-linear at the published EBOPs, the LVN designs of Tab.~\ref{tab:fpga} lead by 1.53 points with the full axis and 0.94 with the trigger words at $N = 16$ (fold means), at about four times the EBOPs.
This lead comes from the operating point: under one 100\,ns budget, JEDI-linear's own designs are larger and close the gap (Sec.~\ref{sec:fpga}).

\begin{table}[t]
  \centering
  \footnotesize\setlength{\tabcolsep}{4pt}
  \begin{tabular}{@{}ll S[table-format=2.2] S[table-format=2.2(2)] S[table-format=2.1] S[table-format=2.1] S[table-format=3.1]@{}}
\toprule
Inputs & Pick & {Acc.\ (\%)} & {Folds (\%)} & {Lat.\ (ns)} & {LUT (k)} & {EBOPs (k)} \\
\midrule
\multicolumn{7}{@{}l}{$N = 16$} \\
\cmidrule{1-7}
full axis & published & 71.95 & {--} & 53.6 & 43.8 & 57.2 \\
full axis & paper EBOPs & 71.48 & 71.38(58) & 56.3 & 31.1 & 55.4 \\
trigger & paper EBOPs & 70.87 & 70.66(20) & 55.4 & 30.8 & 55.8 \\
\midrule
\multicolumn{7}{@{}l}{$N = 50$ (published design at $N = 64$)} \\
\cmidrule{1-7}
full axis & published & 80.92 & {--} & 60.9 & 70.7 & 102.7 \\
full axis & paper EBOPs & 80.66 & 80.52(32) & 63.6 & 51.5 & 99.6 \\
trigger & paper EBOPs & 79.18 & 79.74(81) & 58.0 & 49.7 & 98.4 \\
\midrule
\multicolumn{7}{@{}l}{$N = 150$ (published design at $N = 128$)} \\
\cmidrule{1-7}
full axis & published & 80.91 & {--} & 81.5 & 97.8 & 144.4 \\
full axis & paper EBOPs & 81.09 & 81.00(17) & 73.6 & 88.9 & 167.6 \\
trigger & paper EBOPs & 80.49 & 80.36(43) & 67.0 & 70.5 & 145.2 \\
\bottomrule
\end{tabular}

  \caption{
  The reproduction of JEDI-linear's published designs (Sec.~\ref{sec:fpga}).
  At each $N$, the design of Table~II of Ref.~\cite{Que:2025mhf}, from its own reports at a 2\,ns clock target that it misses (published), and our checkpoint nearest its EBOPs (paper EBOPs), implemented at a 5\,ns target.
  Inputs as in Tab.~\ref{tab:fpga}.
  Acc.: share of correctly tagged test jets of the model trained on the dataset's own split, whose latency, LUTs and EBOPs (at the trained bit widths) are given; Folds: mean over the five folds, sample standard deviation in the last digits.
  }
  \label{tab:fpga_repro}
\end{table}

\paragraph{Inputs.}
The trigger words hold $p_\mathrm{T}$ in 14 bits with a step of 0.25\,GeV and each angle in 10 bits with a step of $2^{-8}$\,rad.
Evaluated on these words, the floating-point networks lose at most 0.14 points in macro accuracy, so the inputs do not explain the accuracy that quantisation costs.
At $N = 16$, where 99\,\% of the jets are truncated, the full axis is worth 2.0 points to floating-point JEDI-linear and 0.3 to the two-block LVN. 

\paragraph{Latency ablation.}
Tab.~\ref{tab:fpga_ablation} led to the design of Sec.~\ref{sec:fpga_training}: at $N = 16$ it switches off the parts of the one-block network in turn, after a 100-epoch fine-tuning at a fixed $\beta = 3 \times 10^{-7}$.
The gate and the stream cost the most cycles.
The tensor invariants cost one cycle and carry the tight working point, where the rejection falls from 219 to 157 without them, so the design keeps them, with the second MLP layer.

\begin{table}[t]
  \centering
  \footnotesize\setlength{\tabcolsep}{4pt}
  \begin{tabular}{@{}lll S[table-format=2.2] S[table-format=2.0] S[table-format=-1.2] S[table-format=3.0] S[table-format=3.0]@{}}
\toprule
$N$ & Inputs & Model & {Acc.\ (\%)} & {Cycles} & {WNS (ns)} & {FF (k)} & {EBOPs (k)} \\
\midrule
16 & full axis & JEDI-linear & 73.90 & 16 & 0.01 & 70 & 216 \\
 &  & LVN & 72.89 & 18 & 0.02 & 79 & 244 \\
 & trigger & JEDI-linear & 71.44 & 17 & -0.08 & 83 & 271 \\
 &  & LVN & 71.64 & 18 & 0.10 & 53 & 239 \\
\midrule
50 & full axis & JEDI-linear & 81.44 & 17 & -0.43 & 118 & 367 \\
 &  & LVN & 81.74 & 19 & -0.01 & 105 & 474 \\
 & trigger & JEDI-linear & 81.31 & 16 & -0.06 & 101 & 320 \\
 &  & LVN & 81.73 & 19 & -0.11 & 113 & 516 \\
\midrule
150 & full axis & JEDI-linear & 81.72 & 16 & -0.12 & 81 & 280 \\
 &  & LVN & 82.14 & 20 & -1.35 & 189 & 771 \\
 & trigger & JEDI-linear & 81.50 & 16 & 0.08 & 84 & 298 \\
 &  & LVN & 82.27 & 20 & -1.62 & 193 & 807 \\
\midrule
150 & full axis & LVN$^\ddagger$ & 80.54 & 19 & 0.02 & 106 & 399 \\
\bottomrule
\end{tabular}

  \par\smallskip
  {\raggedright $^\ddagger$A later checkpoint of the full-axis LVN training, the only LVN design that Vivado places under 100\,ns at $N = 150$.\par}
  \caption{
  What Tab.~\ref{tab:fpga} leaves out of its designs: test accuracy, clock cycles, worst negative slack at the 5\,ns target (WNS), flip-flops and EBOPs at the trained bit widths, all of the model trained on the dataset's own split.
  }
  \label{tab:fpga_designs}
\end{table}

\begin{table}[t]
  \centering
  \footnotesize\setlength{\tabcolsep}{4pt}
  \begin{tabular}{@{}l S[table-format=2.2] S[table-format=3.0] S[table-format=2.0] S[table-format=3.0] S[table-format=2.0] S[table-format=3.0] S[table-format=3.0]@{}}
\toprule
Network & {Acc.\ (\%)} & {$1/\varepsilon_\mathrm{B}$} & {Cycles} & {Lat.\ (ns)} & {LUT (k)} & {DSP} & {EBOPs (k)} \\
\midrule
One block & 71.64 & 255 & 32 & 163 & 96 & 846 & 225 \\
without the gate & 71.57 & 257 & 24 & 119 & 99 & 782 & 216 \\
and the 64-wide head layer & 71.53 & 251 & 23 & 120 & 78 & 803 & 173 \\
and the second MLP layer & 70.83 & 232 & 21 & 109 & 73 & 703 & 161 \\
and the stream & 70.71 & 219 & 17 & 86 & 68 & 782 & 163 \\
and the tensor invariants & 70.09 & 157 & 16 & 78 & 43 & 206 & 94 \\
\bottomrule
\end{tabular}

  \caption{
  The latency ablation of the one-block LVN at $N = 16$ on the trigger words.
  Each row also drops what the rows above it dropped.
  Acc.: share of correctly tagged test jets; $1/\varepsilon_\mathrm{B}$ at $\varepsilon_\mathrm{S} = 30\,\%$, averaged over the classes.
  }
  \label{tab:fpga_ablation}
\end{table}

\section{Resource usage}
\label{app:resources}

Tab.~\ref{tab:resources} estimates the compute of this work at 8\,400 H100 GPU hours, three quarters of them in the hyperparameter searches.
The runs shared H100, L40S and V100S cards and MIG slices of the H100, so each search trial and training counts its recorded wall-clock time times the share of an H100 that it held: $1/k$ for $k$ processes on a card, 1/7 and 3/7 for a MIG 1g and 3g slice, and 1/2 and 1/3 of a card for an L40S and a V100S.
These shares are known per campaign and not per run, so the figures hold to some tens of per cent; every process on a whole H100 would have given 31\,000 GPU hours, an upper bound.
The table leaves out development runs, about 500 GPU hours of superseded runs, and the CPU work of the BDTs and the FPGA synthesis.

\begin{table}[!h]
  \centering
  \footnotesize\setlength{\tabcolsep}{6pt}
  \begin{tabular}{@{}l *{5}{r}@{}}
    \toprule
    & \multicolumn{2}{c}{\texttt{hls4ml}} & \multicolumn{2}{c}{Top tagging} & \\
    \cmidrule(lr){2-3} \cmidrule(lr){4-5}
    Models & Search & Training & Search & Training & Total \\
    \midrule
    DeepSets, MLP, Linformer, JEDI-linear & 590 & 100 & 440 & 110 & 1\,200 \\
    JetFormer & 1\,300 & 110 & 700 & 240 & 2\,400 \\
    LorentzNet & 600 & 33 & {--} & 35 & 670 \\
    PELICAN & 1\,300 & 110 & {--} & 92 & 1\,500 \\
    L-GATr-slim & 700 & 36 & {--} & 46 & 780 \\
    LLoCa & 600 & 91 & {--} & 71 & 770 \\
    LVN and moment models & 23 & 2 & 17 & 3 & 44 \\
    Jet-level MLPs & 2 & {--} & {--} & {--} & 2 \\
    \midrule
    JEDI-linear, quantised & {--} & 260 & {--} & 310 & 570 \\
    LVN, quantised & 11 & 370 & 8 & 88 & 470 \\
    \midrule
    Total & 5\,200 & 1\,100 & 1\,200 & 990 & 8\,400 \\
    \bottomrule
  \end{tabular}
  \caption{
  Estimated compute in H100 GPU hours, to two significant figures.
  Search: the hyperparameter studies; Training: the main and fold trainings with their evaluations.
  The quantised rows include the floating-point runs they start from or compare with, and the LVN's the searches of its one-block network.
  }
  \label{tab:resources}
\end{table}

\end{document}